\documentclass[aps,prd,nofootinbib,twocolumn,superscriptaddress,preprintnumbers,balancelastpage,longbibliography]{revtex4-1}

\usepackage{bm}
\usepackage{bbm}
\usepackage{appendix}
\usepackage[utf8]{inputenc}
\usepackage{amsmath,amssymb,mathtools,mathrsfs}
\usepackage{graphicx, color, hepunits}
\usepackage[dvipsnames]{xcolor}
\usepackage{float}
\usepackage{multirow}
\usepackage{tikz-feynman} 
 \usepackage{hyperref}
\hypersetup{
    colorlinks=true,       
    linkcolor=blue,        
    citecolor=blue,        
    filecolor=magenta,     
    urlcolor=blue        
}
\usepackage[english]{babel}
\let\vec\mathbf %
\usepackage{tensor}
\usepackage{orcidlink}
\usepackage{tikz}
\usepackage{subcaption}
\usepackage{braket}
\usepackage{amsfonts}
\usepackage[normalem]{ulem}

\usetikzlibrary{calc,arrows.meta,fit,backgrounds}
\renewcommand{\eqref}[1]{Eq.~(\ref{#1})}

\renewcommand{\vec}{\mathbf}

\newcommand{\threej}[6]{\begin{pmatrix}#1 & #2 & #3 \\ #4 & #5 & #6\end{pmatrix}}

\begin{document}

\title{
Molecular Crystal Structure Functions for Dark Matter Detectors 
}

\author{Carlos Blanco~\orcidlink{0000-0001-8971-834X}}
\affiliation{Institute for Gravitation and the Cosmos, The Pennsylvania State University, University Park, PA 16802, USA}
\affiliation{Department of Physics, Princeton University, Princeton, NJ 08544, USA}
\author{Benjamin Lillard~\orcidlink{0000-0001-8496-4808}}
\affiliation{Institute for Gravitation and the Cosmos, The Pennsylvania State University, University Park, PA 16802, USA}

\author{Jack D. Shergold~\orcidlink{0000-0001-5685-9007}}
\affiliation{Department of Mathematical Sciences, University of Liverpool, Liverpool, England}

\date{\today}

\begin{abstract}
Organic molecular crystals are leading candidates for directional dark matter detection, owing to their intrinsic anisotropy and low excitation thresholds. However, the response of a molecular crystal is not simply that of its constituent molecules, as it depends on how they are arranged and interact. Here, we develop a Frenkel exciton model and extend our molecular form factor package, \texttt{SCarFFF}, to compute dynamic structure functions for molecular crystals from first principles. By expressing the crystal Hamiltonian in terms of molecular form factors, exploiting crystal symmetries, and evaluating lattice sums with an automatically optimised Ewald split, \texttt{SCarFFF} is capable of computing crystal structure functions including the first 80 exciton bands in approximately 2-5 minutes on a CPU. This opens the door to high-throughput screening of molecular crystals for directional direct dark matter detection.

\end{abstract}

\maketitle

\section{Introduction}
\label{sec:introduction}

Dark matter is everywhere, and somehow nowhere: it accounts for five times as much of the Universe as regular matter, but has yet to leave an unambiguous signal in any of our detectors. In our incessant pursuit for sensitivity to ever smaller dark matter (DM) masses and couplings, our detectors have become increasingly complex~\cite{XENON:2019gfn, DarkSide:2018ppu, PandaX:2022xqx, SENSEI:2023zdf, DAMIC-M:2023gxo, SuperCDMS:2018mne, Hochberg:2015pha, Schutz:2016tid, Hochberg:2016ntt, Essig:2016crl, Blanco:2022pkt, Blanco:2022cel}, necessitating sophisticated models of their response when struck by a DM particle. Scintillating, organic molecular crystals, the focus of this work, are one such example. Owing to their intrinsic anisotropy, they have emerged as a leading candidate for \textit{directional} DM detection through sidereal modulation~\cite{Blanco:2021hlm,Lillard:2026jdo}. As the Earth rotates, the changing orientation of the crystal with respect to the DM wind results in a signal that varies over the course of a sidereal day, yielding a discovery significance that keeps growing with exposure even in the presence of an unknown background~\cite{Blanco:2026kda}.

With tens, or even hundreds of electrons per system, modelling the response of an isolated molecule is an exceptional challenge, historically requiring dedicated studies for a single candidate~\cite{Blanco:2019lrf, Blanco:2021hlm}. The advent of \texttt{SCarFFF}\footnote{\texttt{SCarFFF}: \url{https://github.com/jdshergold/SCarFFF}}, a recently published software package for computing molecular transition form factors, has made such calculations routine. Combining linear response time-dependent density functional theory (TD-DFT), analytic integration, and GPU acceleration, \texttt{SCarFFF} is capable of computing molecular transition form factors in around a second. Paired with~\texttt{VSDM}~\cite{Lillard:2023qlx,Lillard:2023cyy,Lillard:2025aim}, which decouples the material response from the DM velocity distribution, a full daily modulation analysis for a new molecule can be completed in around a minute~\cite{Blanco:2025sgv}. However, the isolated molecular response is just part of the story. Molecular crystals are comprised of repeating unit cells, each containing several weakly interacting molecules with relative orientations and positions fixed by symmetry. The effect of symmetries on modulation signals has already been explored in depth for an incoherent crystal model, which neglects intermolecular interactions, in~\cite{Lillard:2026jdo}. There it was demonstrated that crystal symmetry can suppress, or even completely remove the leading contribution to modulation signals from an isolated molecule.  

In this work we extend \texttt{SCarFFF} framework to molecular crystals, taking into account the effects of crystal symmetries and intermolecular Coulomb interactions within a Frenkel exciton model. These interactions delocalise excitations across molecules, producing collective crystal eigenstates and exciton band structure. We introduce the Frenkel exciton model and crystal Hamiltonian in Section~\ref{sec:Frenkel}, and the associated crystal structure function in Section~\ref{sec:crystalStructureFunction}. In Section~\ref{sec:implementation}, we describe the implementation of molecular crystal calculations within \texttt{SCarFFF}, including the techniques that make our implementation efficient, and the zeroth-order, incoherent approximation, which retains crystal symmetries but neglects intermolecular interactions. Finally, we give examples of structure functions for several molecular crystals and verify our numerical implementation in Section~\ref{sec:demonstrations}, before concluding in Section~\ref{sec:conclusions}.

\subsection{Scattering Rates and Structure Functions}
\label{sec:structure functions}

Before continuing, we briefly review DM scattering rates and their dependence on structure functions. The differential scattering rate of nonrelativistic DM on electrons in a molecular crystal is determined by the integral~\cite{Blanco:2025sgv,Trickle:2019nya}
\begin{equation}\label{eq:differentialRate}
    \frac{dR}{dE} = \frac{N_\mathrm{cell} \rho_\chi \bar\sigma_e}{8\pi \mu_{\chi e}^2 m_\chi}\int \frac{d^3q}{q} \eta(\vec{q},E) F_\mathrm{DM}^2(q) S(\vec{q},E),
\end{equation}
where $m_\chi$ and $\rho_\chi$ are, in turn, the DM mass and density, $\mu_{\chi e}$ is the reduced mass of the DM-electron system, $N_\mathrm{cell} = V_\mathrm{crys}/V_\mathrm{cell}$ is the number of unit cells, each with volume $V_\mathrm{cell}$, in the target crystal with macroscopic volume $V_\mathrm{crys}$. The DM form factor and momentum-independent scattering cross section are given in terms of the free electron scattering amplitude, $\mathcal{M}(q)$, as
\begin{equation}
    F_\mathrm{DM}^2(q) = \frac{|\mathcal{M}(q)|^2}{|\mathcal{M}(\alpha_\mathrm{EM}  m_e)|^2}, \quad \bar\sigma_e =  \frac{\mu_{\chi e}^2  \left| \mathcal M(\alpha_\mathrm{EM} m_e) \right|^2 }{16 \pi m_e^2 m_\chi^2},
\end{equation}
with $\alpha_\mathrm{EM}$ the fine-structure constant. More generally, $F_\mathrm{DM}^2$ may also be a function of the DM velocity~\cite{Catena:2019gfa}. The remaining pieces of~\eqref{eq:differentialRate} are the integrated velocity distribution, $\eta(\vec{q},E)$, and dynamic structure function, $S(\vec{q},E)$, which are given by
\begin{align}
    \eta(\vec{q},E) &= 2 q \int d^3v\, g_\chi(\vec{v}) \, \delta\!\left(E+\frac{q^2}{2m_\chi} - \vec{q}\cdot\vec{v}\right), \\
    S(\vec{q},E) &= \sum_{n} |f_{n,\mathrm{uc}}(\vec{q})|^2 \delta\big(E-\Delta E_n(\vec{q})\big), \label{eq:dynamicStructureFunction}
\end{align}
with $g_\chi(\vec{v})$ the DM velocity distribution, $f_{n,\mathrm{uc}}(\vec{q})$ the material transition form factor for a unit cell of the crystal at finite-momentum transfer, $\vec{q}$, and $\Delta E_n$ the excitation energy of exciton band $n$. Note that alternative normalisations of the structure function are common, \textit{e.g.} an overall multiplicative factor of $2\pi/V_\mathrm{cell}$ outside the sum~\cite{Trickle:2019nya}. We choose the above normalisation such that the energy-integrated structure function is equal to the sum of squared form factors over exciton bands, matching~\cite{Dreyer:2026bmz}. For a free molecule, the state energy is independent of momentum transfer, such that the differential rate in~\eqref{eq:differentialRate} is easily integrated, and then rewritten as a sum over transition form factors. The introduction of band structure complicates things for molecular crystals, and motivates constructing the structure function instead.

In general, the form factor is the Fourier transform of the transition density:
\begin{equation}\label{eq:formFactorDefinition}
    f_s(\vec q) = \int d^3r \, \Phi^{g \to s}(\vec{r}) \,e^{i\vec{q}\cdot \vec{r}},
\end{equation}
which is expressed in terms of the electron density operator, $\hat n_e(\vec{r})$, and the many-body initial and final states of the target, $\ket{\Psi_g}$ and $\ket{\Psi_s}$, as
\begin{equation}
    \Phi^{g \to s}(\vec{r}) = \braket{\Psi_s|\hat n_e(\vec{r})|\Psi_g}.
\end{equation}
For an isolated molecule these are the monomer ground and excited states of Section~\ref{sec:Frenkel}, whilst for the crystal they are $\ket{G}$ and the Bloch states $\ket{\Psi_n(\vec{k})}$ of Section~\ref{sec:crystalStructureFunction}. Here, and throughout the remainder of this paper, ``monomer'' will refer to a free, isolated molecule.
We give the form of the electron density operator, along with details on the construction of the transition density and several additional densities needed for crystal calculations in Appendix~\ref{app:densities}.

The construction of form factors for isolated molecules has been discussed at length in~\cite{Blanco:2025sgv}, and forms the basis of the \texttt{SCarFFF} package. In this work, we extend \texttt{SCarFFF} to structure factors for molecular crystals, taking into account the effects of intermolecular Coulomb interactions within a Frenkel exciton model, and exchange using Thomas-Fermi-Dirac (TFD) theory. Explicitly, we will compute the spherical structure factor coefficients
\begin{equation}\label{eq:Slm}
    S_{\ell m}(q, E) = \int d^2\Omega_q\, S(\vec{q}, E) Y_{\ell m}(\hat q),
\end{equation}
with $Y_{\ell m}$ a real spherical harmonic. The spherical harmonic  decomposition is particularly convenient for rate calculations, as it allows for the construction of the partial rate matrix~\cite{Lillard:2023qlx,Lillard:2025aim}
\begin{equation}
    \frac{dK_{mm'}^{(\ell)}}{dE} = \int dq\,\eta_{\ell m}(q,E) \frac{ q F_\mathrm{DM}^2(q)}{8\pi\mu_{\chi e}^2 m_\chi} S_{\ell m'}(q,E),
\end{equation}
with $\eta_{\ell m}$ the analogously defined integrated velocity coefficients. In particular, the partial rate matrix formalism allows one to take full advantage of directional materials such as molecular crystals, by allowing for rapid rate and modulation signal calculations over many relative wind--detector orientations, $\mathcal{R}$, through the relation
\begin{equation}
    \frac{dR}{dE} = N_\mathrm{cell} \rho_\chi \bar{\sigma}_e \sum_{\ell,m,m'} G^{(\ell)}_{mm'}(\mathcal{R}) \frac{dK_{mm'}^{(\ell)}}{dE},
\end{equation}
Crucially, the partial rate matrix formalism completely decouples the astrophysics, via $\eta_{\ell m}$, from the material dependence, through $S_{\ell m}$, allowing rate calculations to be repeated for multiple DM wind models, materials, and combinations thereof once the coefficients are known.

\section{Frenkel Exciton Model}
\label{sec:Frenkel}

Unlike covalent or ionic solids, organic molecular crystals are held together by weak intermolecular forces, such that the electronic structure of each molecule remains largely intact upon crystallisation. Their electronic excitations are therefore very similar to those of the free molecules, but are no longer localised: Coulomb interactions between neighbouring molecules allow excitations to ``hop'', or transfer, from one molecule to another, mixing monomer excitations into collective crystal states. In this section we discuss how these collective states are constructed from the excited states of an isolated molecule.

We start with a single molecule. This molecule is of a specific species, which we will denote $A$, and may be in an excited singlet state, denoted by $s \in \{1, \dots, n_\mathrm{tr}\}$, with $n_\mathrm{tr}$ labelling the highest energy state in our excitation basis. Alternatively, it may be in the ground state, for which we instead use the symbol $g$. The state of a single molecule is therefore denoted $\ket{A,s}$, if excited, or $\ket{A,g}$, if it resides in its ground state. 

An ideal molecular crystal is comprised of a large number, $N_\mathrm{cell}$, of identical unit ells, separated by lattice vectors, $\vec{R}$, which in turn contain several molecules. Within each unit cell, there may be several symmetry-equivalent copies of the same molecule species, $A$, each related by a space group symmetry operation $\Lambda_i$, the combined action of a translation vector and (improper) rotation. Note that different species labels, say $A$ and $B$, may refer to both chemically distinct molecules, \textit{e.g.} benzene and pyridine, or the same kind of molecule with different geometries, which may occur in crystal. The combined lattice translation and space group symmetry operation, $\Lambda_{i}(\vec{R})$, acts on a position vector according to
\begin{equation}
    \Lambda_i(\vec{R}) \vec{r} = \mathcal{R}_i \vec{r} + \bm\tau_i + \vec{R},
\end{equation}
with $\bm\tau$ a translation vector, and $\mathcal{R} \in O(3)$ an (improper) rotation matrix. Consequently, it will be useful to define the unitary operator, $\hat U_{\Lambda_i}(\vec{R})$, that maps a reference molecule in the crystal to its symmetry equivalent copies, as
\begin{equation}\label{eq:unitaryOperator}
    \ket{\vec{R},A_i,s} = \hat U_{\Lambda_i}(\vec{R}) \ket{A,s}.
\end{equation}
We call $A_i = \Lambda_i(A)$ the $i^\mathrm{th}$ image of the reference molecule $A$, so that the molecules of species $A$ in the unit cell are the unique images $A_1, \dots, A_{n_A}$, typically with $A_1 = A$ such that $\Lambda_1$ is the identity operation. If $A$ sits in a special position in the unit cell, such as on an inversion centre, several space group operations will map it onto the same image, in which case we take one $\Lambda_i$ for each image. 

To model our crystal, we work within the Frenkel approximation, where the crystal eigenstates are built from states with a single excited molecule, neglecting states with two or more excited molecules. Introducing the shorthand $\alpha = (\vec{R},A_i)$ to label a molecular site within the crystal, $\lambda = (A,s)$ for the specific excitation $s$ on molecule $A$, and $\lambda_i = (A_i,s)$ when referring to the excitation of a specific image, our basis of states is then
\begin{equation}\label{eq:frenkelEigenstates}
    \ket{\vec{R},\lambda_i} = \ket{s_\alpha} \bigotimes_{\gamma \neq \alpha} \ket{g_\gamma}, \qquad \ket{G} = \bigotimes_{\gamma} \ket{g_\gamma},
\end{equation}
with $\ket{G}$ the crystal ground state. It follows from the orthonormality of the local monomer states that the Frenkel states defined above~\eqref{eq:frenkelEigenstates} are also orthonormal:
\begin{equation}
    \braket{\vec{R},\lambda_i|\vec{R}',\lambda'_j} = \delta_{\lambda_i\lambda'_j}\delta_{\vec R,\vec{R}'}.
\end{equation} 
The product state definition in~\eqref{eq:frenkelEigenstates} omits antisymmetrisation over orbitals in neighbouring molecules, and consequently the effects of exchange. This approximation may not be appropriate for all molecular crystals, in particular when its constituents are either tightly packed, or have large contributions from diffuse orbitals such that the electron densities of nearby molecules overlap. For these states, the direct Coulomb interaction will place excitations at too low an energy, possibly by several eV. We therefore follow a similar approach to~\cite{tfd} and correct for this effect using the Thomas-Fermi-Dirac correction discussed in Appendix~\ref{app:tfd}, which additionally includes a nonadditive kinetic energy correction.

As the crystal Hamiltonian must be invariant under translations by a lattice vector, its eigenstates can be chosen to be eigenstates of the lattice translation operator. These are the Bloch states
\begin{equation}\label{eq:blochState}
    \ket{\Psi_n(\vec{k})} = N_\mathrm{cell}^{-\frac{1}{2}} \sum_{\vec{R},\lambda_i} e^{i\vec{k}\cdot \vec R} C^{(n)}_{\lambda_i}(\vec{k}) \ket{\vec{R},\lambda_i},
\end{equation}
where $n$ denotes the $n^\text{th}$ excited state with crystal momentum $\vec{k}$, which we restrict to the first Brillouin zone, since $\vec{G} \cdot \vec{R} \in  2\pi \mathbb{Z}$ for every reciprocal lattice vector $\vec{G}$. Imposing that the crystal be periodic, the crystal momentum takes $N_\mathrm{cell}$ discrete values within the first Brillouin zone, which become continuous in the limit of a macroscopic crystal. The factor $1/\sqrt{N_\mathrm{cell}}$ ensures that the states are normalised, provided that
\begin{equation}
    \sum_{\lambda_i} \left|C^{(n)}_{\lambda_i}(\vec{k})\right|^2 = 1.
\end{equation}
All that remains is to specify the intermolecular interactions that mix the monomer eigenstates.

\subsection{Crystal Hamiltonian}
\label{sec:hamiltonian}
The eigenstates of free molecules are modified upon crystallisation by electromagnetic interactions with their surroundings. The Hamiltonian describing the crystal excitations is therefore~\cite{A_S_Davydov_1964}
\begin{equation}\label{eq:operatorHamiltonian}
    \hat H_\mathrm{crys} = \hat H_0 + \hat V_\mathrm{int} + \hat V_\otimes,
\end{equation}
where $\hat H_0$ is the unperturbed crystal Hamiltonian built from the sum of the monomer Hamiltonians, $\hat V_\mathrm{int}$ is the interaction potential, and $\hat V_\otimes$ is the local Thomas-Fermi-Dirac correction. Our crystal excitations are the eigenstates of this Hamiltonian, and satisfy
\begin{equation}
    \hat H_\mathrm{crys} \ket{\Psi_n(\vec{k})} = \left[E_G + \Delta E_n(\vec{k}) \right]\ket{\Psi_n(\vec{k})},
\end{equation}
with $E_G = \braket{G|\hat H_\mathrm{crys}|G}$ the ground-state energy of the crystal, and $\Delta E_n(\vec{k})$ the excitation energy of crystal state $n$. Substituting in the Bloch state of~\eqref{eq:blochState} and projecting out a specific Frenkel state, we find
\begin{equation}
   \sum_{\lambda_j'}H_{\lambda_i \lambda'_j}(\vec{k}) C_{\lambda_j'}^{(n)}(\vec{k}) = \Delta E_n(\vec{k}) C_{\lambda_i}^{(n)}(\vec{k}),
\end{equation}
such that the state energies and mixing coefficients are the eigenvalues and eigenvectors of the Hamiltonian matrix $H$, defined by
\begin{equation}
   H_{\lambda_i\lambda'_j}(\vec{k}) = \sum_{\Delta \vec R} e^{i\vec{k}\cdot \Delta \vec{R}} \braket{\vec{0},\lambda_i|\hat H_\mathrm{crys}-E_G|\Delta\vec{R},\lambda_j'}.
\end{equation}
As the crystal is translationally invariant, the physics depends only on lattice separation vectors $\Delta \vec{R}$, and we choose to set $\vec{R} = \vec{0}$. 

The unperturbed Hamiltonian satisfies 
\begin{equation}
    \braket{\vec{0},\lambda_i|\hat H_0| \Delta\vec{R},\lambda'_j} = (E_{G,0} + \Delta E_{\lambda}) \delta_{\lambda_i\lambda'_j}\delta_{\Delta\vec{R},\vec{0}}, 
\end{equation}
with $\Delta E_\lambda$ the excitation energy of monomer state $\lambda$, and $E_{G,0} = \braket{G|\hat H_0|G}$ the sum of monomer ground-state energies. The Hamiltonian matrix subsequently factorises as
\begin{align}\label{eq:energyMatrixIntermediate}
    H_{\lambda_i\lambda'_j}(\vec{k}) &= \Delta E_\lambda \delta_{\lambda_i \lambda'_j} + D_{\otimes,\lambda_i\lambda_j'}\notag\\
    &+\sum_{\Delta \vec R} e^{i\vec{k}\cdot \Delta \vec{R}} V_{\lambda_i\lambda'_j}(\Delta \vec{R}).
\end{align}
Here $D_{\otimes,\lambda_i\lambda_j'}$ contains the nonadditive kinetic energy and exchange corrections, and the $V_{\lambda_i\lambda_j}$ is the matrix element of the interaction Hamiltonian, given by
\begin{equation}\label{eq:Vllp}
    V_{\lambda_i \lambda_j'}(\Delta\vec{R}) = \braket{\vec{0},\lambda_i|\hat V_\mathrm{int}-E_{G,\mathrm{int}}|\Delta\vec{R},\lambda_j'}.
\end{equation}
As we are interested in the excitation spectrum, both $D_{\otimes}$ and $V$ are measured relative to their ground state corrections, $E_{G,\otimes} = \braket{G|\hat V_\otimes|G}$ and $E_{G,\mathrm{int}} = \braket{G|\hat V_\mathrm{int}|G}$, respectively. Specialising to direct Coulomb interactions between molecules, and following the steps in Appendix~\ref{app:directCoulomb}, the Hamiltonian matrix becomes
\begin{align}
    H_{\lambda_i\lambda_j'}(\vec{k}) &= \Delta E_{\lambda} \delta_{\lambda_i\lambda_j'} + D_{\otimes,\lambda_i\lambda_j'}+D_{\lambda_i\lambda_j'} \notag\\
    &+\sum_{\Delta \vec{R}} e^{i\vec{k}\cdot \Delta\vec{R}} J_{\lambda_i\lambda_j'}(\Delta\vec{R}), 
\end{align}
where the matrix $D$ accounts for shifts in excitation energies due to the electrostatic background of surrounding ground-state molecules with its diagonal terms, and its off-diagonal terms mix excitations on the same molecule. The remaining term, $J$, mixes excitations on different molecules throughout the crystal.

\section{Crystal Structure Function}
\label{sec:crystalStructureFunction}
Our goal is to determine the dynamic structure function, for which we require the unit cell form factor. We begin with the crystal transition density, defined in terms of the Bloch states by
\begin{equation}\label{eq:crystalDensity}
    \Phi^{G\to n}_\mathrm{crys}(\vec{k},\vec{r}) = \braket{ \Psi_n(\vec{k})|\hat n(\vec{r})|G}.
\end{equation}
Expanding out the Bloch state and density operator, $\hat n(\vec{r})=\sum_{\alpha} \hat n_\alpha(\vec{r})$, this can be written as the sum of equal, translated contributions
\begin{equation}
    \Phi^{G\to n}_\mathrm{crys}(\vec{k},\vec{r}) = N_\mathrm{cell}^{-\frac{1}{2}}\sum_{\vec{R},\lambda_i} e^{-i\vec{k}\cdot \vec{R}}C_{\lambda_i}^{(n)*}(\vec{k}) \Phi_{\alpha}^{g\to s}{(\vec{r}}),
\end{equation}
with $\Phi_{\alpha}^{g\to s}{(\vec{r}}) = \braket{s_\alpha|\hat n_\alpha(\vec{r})|g_\alpha}$ the monomer transition density at site $\alpha = (\vec{R},A_i)$. Using translational symmetry, we can relate the individual monomer contributions at each site to that of a reference cell at the origin, $\vec{R} = \vec{0}$:
\begin{equation}
    \Phi_{\alpha}^{g \to s}(\vec{r}) = \Phi_{A_i}^{g\to s}(\vec{r}-\vec{R}).
\end{equation}
Consequently, by defining the \textit{unit cell} transition density in terms of the reference monomer densities
\begin{equation}
    \Phi^{G \to n}_{\mathrm{uc}}(\vec{k},\vec{r}) = \sum_{\lambda_i} C_{\lambda_i}^{(n)*}(\vec{k}) \Phi_{A_i}^{g\to s}{(\vec{r}}),
\end{equation}
the crystal transition density can be rewritten
\begin{equation}
    \Phi^{G\to n}_\mathrm{crys}(\vec{k},\vec{r}) = N_\mathrm{cell}^{-\frac{1}{2}} \sum_{\vec{R}} e^{-i\vec{k}\cdot \vec{R}}\Phi^{G \to n}_\mathrm{uc}(\vec{k},\vec{r} -\vec{R}).
\end{equation}
As such, each unit cell contributes the same spatial profile to the total crystal form factor, weighted by a Bloch phase. The corresponding crystal form factor is
\begin{align}\label{eq:crystalFormFactor}
    f_{n,\mathrm{crys}}(\vec{k},\vec{q}) &= \int d^3r\, e^{i\vec{q}\cdot \vec r} \Phi^{G\to n}_\mathrm{crys}(\vec{k},\vec{r}) \notag \\
    &= N_\mathrm{cell}^{-\frac{1}{2}} f_{n,\mathrm{uc}}(\vec{k},\vec{q})\sum_\vec{R} e^{i(\vec{q}-\vec{k})\cdot \vec{R}},
\end{align}
where we have defined the unit cell form factor
\begin{align}\label{eq:ucFF}
    f_{n,\mathrm{uc}}(\vec{k},\vec{q}) &= \int d^3r\,e^{i \vec{q}\cdot \vec{r}} \Phi_{\mathrm{uc}}^{G\to n}(\vec{k},\vec{r}) \notag\\
    &= \sum_{\lambda_i} C_{\lambda_i}^{(n)*}(\vec{k}) f_{\lambda_i}(\vec{q}),
\end{align}
with $f_{\lambda_i}(\vec{q})$ the monomer transition form factor for excitation $\lambda_i = (A_i,s)$ on molecule $A_i$. The lattice sum appearing in~\eqref{eq:crystalFormFactor} evaluates to
\begin{equation}\label{eq:finiteLatticeSum}
    \sum_\vec{R} e^{i(\vec{q}-\vec{k})\cdot \vec{R}} = N_\mathrm{cell} \sum_\vec{G} \delta_{\vec{k},\vec{q}-\vec{G}}
\end{equation}
with $\vec{G}$ a reciprocal lattice vector. As a result, only modes with $\vec{k} = \vec{q} - \vec{G}$ contribute to the crystal form factor. The dynamic structure function of the crystal follows by summing over all excitations
\begin{equation}
    \sum_{n,\vec{k}} |f_{n,\mathrm{crys}}(\vec{q})|^2 \delta(E-\Delta E_{n}(\vec{k})) = N_\mathrm{cell} S(\vec{q},E),
\end{equation}
which, after accounting for the factors of $N_\mathrm{cell}$ from the lattice sums and the normalisation of the crystal form factor, leads directly to the form of the differential rate given in~\eqref{eq:differentialRate}. It follows that $\vec{k}$ restricted to the first Brillouin zone is completely specified by the momentum transfer, $\vec{q}$. We therefore drop the explicit $\vec{k}$ dependence of the form factors in what follows. In the limit of a truly infinite crystal, $N_\mathrm{cell} \to \infty$, the crystal momenta become continuous, and~\eqref{eq:finiteLatticeSum} becomes the Poisson summation formula
\begin{equation}\label{eq:poissonSummation}
     \sum_\vec{R} e^{i(\vec{q}-\vec{k})\cdot \vec{R}} = \frac{(2\pi)^3}{V_\mathrm{cell}} \sum_\vec{G} \delta^{(3)}(\vec{q}- \vec{k} - \vec{G}),
\end{equation}
which we will use to evaluate the long range lattice sums in Appendix~\ref{app:longRange}.

The final step is to express the unit cell form factor in terms of reference monomer form factors. Using the unitary operator defined in~\eqref{eq:unitaryOperator} that translates and orients molecules in the crystal according to its symmetries, we can write
\begin{align}\label{eq:densityImage}
    \Phi_{A_i}^{g \to s}(\vec{r}) &= \braket{A,s|\hat U^\dagger_{\Lambda_i}(\vec{0}) \hat n(\vec{r}) \hat{U}_{\Lambda_i}(\vec{0})|A,g} \notag \\
    &= \Phi^{g\to s}_A\left(\mathcal{R}^{-1}_i(\vec{r}-\bm{\tau}_i)\right),
\end{align}
with $\Phi_{A}^{g \to s}$ the transition density for a reference molecule of species $A$. Correspondingly, the unit cell form factor can be written in terms of a small set of rotated and rephased form factors, one for each molecule species in the unit cell
\begin{equation}
    f_{n,\mathrm{uc}}(\vec{q}) = \sum_{\lambda_i} C_{\lambda_i}^{(n)*}(\vec{k}) e^{i\vec{q}\cdot \bm{\tau}_i} f_{\lambda}\left(\mathcal{R}_i^{-1} \vec{q}\right).
\end{equation}
The reference form factors are precisely what \texttt{SCarFFF} was designed to compute. As such, once the eigenvectors, $C_{\lambda_i}^{(n)}$, are known at each $\vec{k}$, the unit cell form factor can be constructed almost instantaneously.

\section{SCarFFF Implementation}
\label{sec:implementation}
We now discuss the implementation of crystal corrections in \texttt{SCarFFF}. Each calculation requires a Crystallographic Information File (CIF), which details the positions and species of atoms within the unit cell, alongside the crystal symmetries. These files are readily obtained from \textit{e.g.} the Cambridge Structural Database~\cite{Groom:2016CSD}, or the Crystallography Open Database~\cite{Grazulis:2009COD,Grazulis:2012COD}. 

The CIF is read into \texttt{SCarFFF}, following which we use \texttt{pymatgen}~\cite{ONG2013314} to identify the unique molecular species and conformers, $A,B,\dots$, and the symmetry operations relating them to their respective images, $A_i,B_j,\dots$, within the unit cell. Using the spherical grid method detailed at length in~\cite{Blanco:2025sgv}, we then compute the spherical harmonic coefficients, $f_{\lambda,\ell m}(q)$, for each excitation $s$ of every unique reference monomer $A$, with $\lambda = (A,s)$. These are related to the three-dimensional form factor by
\begin{equation}
    f_{\lambda}(\vec{q}) = \sum_{\ell,m} f_{\lambda,\ell m}(q) Y_{\ell}^{m}(\hat q),
\end{equation}
where $q = |\vec{q}|$ is the modulus of the momentum transfer, and $Y_{\ell}^{m}(\hat q)$ denotes the complex spherical harmonic associated with the momentum transfer direction $\hat q$, and we truncate the sum at some $\ell_\mathrm{max}$. Note that the $f_{\lambda,\ell m}$ coefficients were referred to as the $\mathcal{R}$-tensor in~\cite{Blanco:2025sgv}. We avoid using $\mathcal{R}$ here so as not to conflate the coefficients with rotation matrices, $\mathcal{R}_i$. The coefficients for the rotated images, where necessary, are found using the relations
\begin{align}
    Y_{\ell}^{m}\left(\widetilde{\mathcal{R}}_i^{-1} \hat q\right) &= \sum_{m'} \mathrm{D}_{m'm}^{(\ell)}(\widetilde{\mathcal{R}}_i) Y_{\ell}^{m'}(\hat q), \label{eq:complexHarmonicRotation} \\
    Y_{\ell}^{m}\left(|\mathcal{R}_i| \hat q\right) &= |\mathcal{R}_i|^\ell Y_{\ell}^{m}(\hat{q}),
\end{align}
where $\mathrm{D}^{(\ell)}$ is a Wigner-D matrix which mixes angular modes at fixed $\ell$, and $|\mathcal{R}_i| = \det \mathcal{R}_i = \pm1$, such that $\widetilde{\mathcal R}_i = |\mathcal{R}_i| \mathcal{R}_i \in SO(3)$ is a proper rotation matrix.  This leads to the relations for the rotated image coefficients and form factor
\begin{align}
    f_{\lambda_i,\ell m}(q) &= |\mathcal{R}_i|^{\ell}\sum_{m'} \mathrm{D}_{mm'}^{(\ell)}(\widetilde{\mathcal{R}}_i) f_{\lambda,\ell m'}(q), \label{eq:rotatedAngularCoefficients} \\
    f_{\lambda_i}(\vec{q}) &= e^{i\vec{q}\cdot \bm{\tau}_i} \sum_{\ell,m} f_{\lambda_i,\ell m}(q) Y^{m}_{\ell}(\hat q). \label{eq:angularCoefficients}
\end{align}
The above relations, and their real spherical harmonic analogues, allow us to reuse each reference monomer form factor for its images, without the need for an expensive recomputation on each rotation of the momentum transfer grid. At this stage, we also compute the TFD correction to the Hamiltonian, $D_{\otimes}$, detailed in Appendix~\ref{app:tfd}. 

The next step is to construct the remaining contributions to the Hamiltonian, $H_{\lambda_i\lambda_j}(\vec{k})$, from the direct Coulomb interactions at each crystal momentum, $\vec{k} = \vec{q} - \vec{G}$, and diagonalise to obtain the exciton band energies, $\Delta E_n(\vec{k})$, and mixing coefficients $C_{\lambda_i}^{(n)}(\vec{k})$. In the forms given in~\eqref{eq:rawD} and~\eqref{eq:rawJ}, the $D$ and $J$ matrices that constitute the Hamiltonian are prohibitively expensive to compute, each requiring a six-dimensional integral per $\vec{k}$ point and $(\lambda_i,\lambda_j')$ pair. Additionally, the contributions from both $D$ and $J$ feature lattice sums, which must be truncated at some $R_\mathrm{max}$. As the dominant dipole-dipole contribution to the Coulomb interactions decays as $1/R^3$, whilst the number of molecules in a shell of fixed thickness $dR$ scales as $R^2 dR$, the lattice sums are only conditionally convergent, relying on the cancellation of signed contributions at each $R$. As such, naively performing the lattice sums in real space would require an intractably large $R_\mathrm{max}$, and even then may not converge. We therefore employ Ewald summation to split the sum into short and long range parts, rewriting
\begin{equation}\label{eq:EwaldSplit}
    \frac{1}{|\vec{r}-\vec{r}'|} = \frac{\operatorname{erfc}(\kappa|\vec{r}-\vec{r}'|)}{|\vec{r}-\vec{r}'|} + \frac{\operatorname{erf}(\kappa|\vec{r}-\vec{r}'|)}{|\vec{r}-\vec{r}'|},
\end{equation}
where $\kappa$ is the non-physical Ewald parameter, which controls the split, and where $\operatorname{erf}$ and $\operatorname{erfc}$ are the error function and its complement, respectively. The first term in~\eqref{eq:EwaldSplit} contains the short range interactions, which we evaluate in real space, whilst the second term covers long range interactions, which we rewrite as a reciprocal lattice sum. This split is readily seen by considering the behaviour of the complementary error function at large separations, $r$:
\begin{equation}
    \operatorname{erfc}(r) \sim \frac{e^{-r^2}}{\sqrt{\pi}r},
\end{equation}
and it allows us to safely truncate the real space lattice sum at an exponentially smaller $R_\mathrm{max}$. As we demonstrate in Appendix~\ref{app:longRange}, the reciprocal space lattice sum appearing in the long range term also converges exponentially. Finally, we discuss the choice of Ewald parameter, $\kappa$, in Appendix~\ref{app:ewaldParameter}.

We then simplify the high dimensional integrals significantly by making use of the precomputed monomer form factors. Taking $J$ as an example, we begin by rewriting
\begin{align}
    \frac{\operatorname{erf}(\kappa r)}{r} &= \int \frac{d^3q}{(2\pi)^3} \frac{4\pi}{q^2} e^{i\vec{q}\cdot \vec{r}} e^{-\frac{q^2}{4\kappa^2}}, \\
    \frac{\operatorname{erfc}(\kappa r)}{r} &= \int \frac{d^3q}{(2\pi)^3} \frac{4\pi}{q^2} e^{i\vec{q}\cdot \vec{r}} \left[1-e^{-\frac{q^2}{4\kappa^2}}\right],
\end{align}
for long and short range terms, respectively. Using the definition of the form factor,~\eqref{eq:formFactorDefinition}, we can then perform the spatial integrals to arrive at
\begin{equation}
    \sum_{\Delta \vec{R}} e^{i\vec{k}\cdot \Delta \vec{R}} J_{\lambda_i\lambda_j'}(\Delta\vec{R}) = \mathcal{J}^{\mathrm{SR}}_{\lambda_i\lambda_j'}(\vec{k}) + \mathcal{J}^{\mathrm{LR}}_{\lambda_i\lambda_j'}(\vec{k}),
\end{equation}
with the short range term given by
\begin{align}\label{eq:JSRMain}
    \mathcal{J}^{\mathrm{SR}}_{\lambda_i\lambda_j'}(\vec{k})&=\frac{\alpha_\mathrm{EM}}{2\pi^2}\sum_{\Delta\vec{R}}(1-\delta_{\alpha\beta}) \int \frac{d^3q}{q^2}\, e^{i(\vec{k}-\vec{q})\cdot \Delta\vec{R}} \notag \\
    &\times \left[1-e^{-\frac{q^2}{4\kappa^2}}\right]f_{\lambda_i}(\vec{q}) f^*_{\lambda'_j}(\vec q),
\end{align}
and the long range term found by the appropriate replacement of the Ewald kernel. By replacing the transition densities at each site with the corresponding image form factors, we have already reduced each six-dimensional integral to a three-dimensional integral, and the much larger set of per-site transition density computations to one form factor calculation per unit cell image, $f_{\lambda_i}$. Making extensive use of~\eqref{eq:rotatedAngularCoefficients} and~\eqref{eq:angularCoefficients}, this can be further reduced to just a single form factor computation per molecular species, $A,B,\dots$, in the unit cell. This amounts to just a single form factor computation for the vast majority of crystals of interest to us, or $\mathcal{O}(1)$ when the measured molecular geometries differ slightly between sites due to intermolecular effects. 

As a consequence of the Ewald split, further simplifications to the short and long range terms differ significantly, and are discussed separately in Appendix~\ref{app:Ewald}. The Hamiltonian then takes the form
\begin{align}
    H_{\lambda_i \lambda_j'}(\vec{k}) &= \Delta E_{\lambda} \delta_{\lambda_i \lambda_j'} + D_{\otimes,\lambda_i\lambda_j'}+\mathcal{D}^\mathrm{SR}_{\lambda_i\lambda_j'} + \bar{\mathcal{D}}^\mathrm{LR}_{\lambda_i\lambda_j'} , \notag \\
    &- \mathcal{D}^{\mathrm{self}}_{\lambda_i\lambda_j'} +\mathcal{J}^\mathrm{SR}_{\lambda_i\lambda_j'}(\vec{k}) + \bar{\mathcal{J}}^\mathrm{LR}_{\lambda_i\lambda_j'}(\vec{k}) - \mathcal{J}^{\mathrm{self}}_{\lambda_i\lambda_j'},
\end{align}
with $\mathcal{D}$ and $\mathcal{J}$ corresponding to the direct Coulomb terms that mix states on the same, and different molecules, respectively. We evaluate $D_{\otimes}$ separately using real space quadrature, first using a coarse grid to estimate the error from neglecting each neighbour contribution. Following this, we discard neighbours with summed estimates up some specified cutoff tolerance, which defaults to $5\,\mathrm{meV}$, and then evaluate the corrections from each retained neighbour on a finer grid.  

As constructing and diagonalising the Hamiltonian is by far the most computationally expensive part of the implementation, we use a symmetry-adapted $\vec{q}$ grid and relations between the eigensystems at symmetry-equivalent $\vec{k}$ to minimise the number of diagonalisations that need to be performed. We discuss the grid construction and symmetry reductions used in Appendix~\ref{app:stars}.

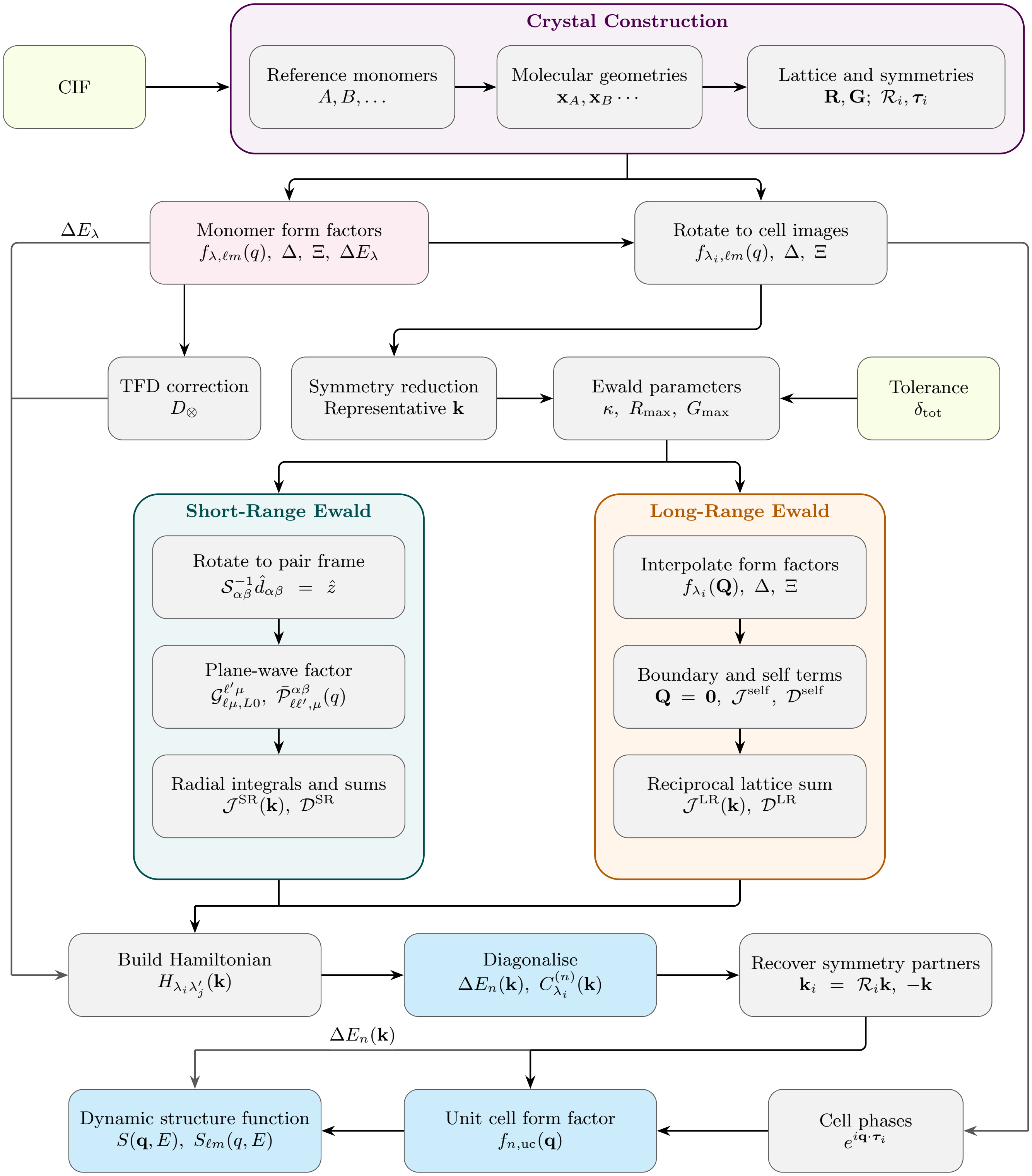
\begin{figure*}[p]
  \centering
  \makebox[\textwidth][c]{%
  \begin{tikzpicture}[
    x=\textwidth, y={-(0.86\textheight-17pt)},
    font=\small,
    proc/.style={
      draw=black!65, rounded corners=7pt,
      fill=black!5, align=center,
      text width=0.225\textwidth,
      minimum height=0.060\textheight,
      inner xsep=4pt, inner ysep=4pt
    },
    output/.style={fill=cyan!18},
    arr/.style={-Stealth, thick, rounded corners=3pt},
    seg/.style={thick, rounded corners=3pt},
    rail/.style={thick, rounded corners=3pt, draw=black!65},
    setbox/.style={
      rounded corners=12pt, thick,
      inner xsep=9pt, inner ysep=14pt
    },
    geomBox/.style={setbox, draw=violet!60!black, fill=violet!6},
    shortBox/.style={setbox, draw=teal!60!black, fill=teal!7},
    longBox/.style={setbox, draw=orange!70!black, fill=orange!8},
    settitle/.style={font=\small\bfseries, anchor=north, align=center},
    edgeLabel/.style={font=\small, fill=white, inner sep=2pt}
  ]
  \path[use as bounding box] (0,-0.025) rectangle (1,1.025);
 
  \node[proc, text width=0.12\textwidth, fill=lime!10] (CIF)
    at (0.085,0.035) {CIF};
  \node[proc, text width=0.18\textwidth] (Species)
    at (0.35,0.035) {Reference monomers\\$A,B,\ldots$};
  \node[proc, text width=0.18\textwidth] (MolGeom)
  at (0.586,0.035) {Molecular geometries\\$\vec{x}_A,\vec{x}_B\cdots$};
  \node[proc, text width=0.23\textwidth] (Geometry)
    at (0.85,0.035) {Lattice and symmetries\\$\vec R,\vec G;\ \mathcal R_i,\bm\tau_i$};
 
  \begin{scope}[on background layer]
    \node[geomBox, fit=(Species)(Geometry), inner ysep=16pt, yshift=4pt] (CrystalBox) {};
    \node[settitle, text=violet!60!black]
      at ([yshift=-2pt]CrystalBox.north) {Crystal Construction};
  \end{scope}
 
  \node[proc, text width=0.25\textwidth, fill=purple!7] (Monomer)
    at (0.29,0.17) {Monomer form factors\\$f_{\lambda,\ell m}(q),\ \Delta,\ \Xi,\ \Delta E_\lambda$};
  \node[proc] (Images)
    at (0.74,0.17) {Rotate to cell images\\$f_{\lambda_i,\ell m}(q),\ \Delta,\ \Xi$};
  \node[proc, text width=0.13\textwidth] (TFD)
    at (0.19,0.305) {TFD correction\\$D_{\otimes}$};
  \node[proc, text width=0.18\textwidth] (Stars)
    at (0.39,0.305) {Symmetry reduction\\Representative $\vec k$};
  \node[proc, text width=0.20\textwidth] (Split)
    at (0.65,0.305) {Ewald parameters\\$\kappa,\ R_\mathrm{max},\ G_\mathrm{max}$};
  \node[proc, text width=0.12\textwidth, fill=lime!10] (Tolerance)
    at (0.90,0.305) {Tolerance\\$\delta_\mathrm{tot}$};
 
  \node[proc] (SR1)
    at (0.28,0.46) {Rotate to pair frame\\ \vspace{2pt} $\mathcal S^{-1}_{\alpha\beta}\hat d_{\alpha\beta}=\hat z$};
  \node[proc] (SR2)
    at (0.28,0.555) {Plane-wave factor\\ \vspace{2pt} $
    \mathcal G_{\ell\mu,L0}^{\ell'\mu},\ \bar{\mathcal P}^{\alpha\beta}_{\ell\ell',\mu}(q)$};
  \node[proc] (SR3)
    at (0.28,0.65) {Radial integrals and sums\\$\mathcal J^{\mathrm{SR}}(\vec k),\ \mathcal D^{\mathrm{SR}}$};
 
  \node[proc] (LR1)
    at (0.72,0.46) {Interpolate form factors\\$f_{\lambda_i}(\vec Q),\ \Delta,\ \Xi$};
  \node[proc] (LR2)
    at (0.72,0.555) {Boundary and self terms\\$\vec Q=\vec0,\ \mathcal J^{\mathrm{self}},\ \mathcal D^{\mathrm{self}}$};
  \node[proc] (LR3)
    at (0.72,0.65) {Reciprocal lattice sum\\$\mathcal J^{\mathrm{LR}}(\vec k),\ \mathcal D^{\mathrm{LR}}$};
 
  \begin{scope}[on background layer]
    \node[shortBox, fit=(SR1)(SR2)(SR3), inner ysep=20pt] (ShortBox) {};
    \node[longBox, fit=(LR1)(LR2)(LR3), inner ysep=20pt] (LongBox) {};
    \node[settitle, text=teal!60!black]
      at ([yshift=-2pt]ShortBox.north) {Short-Range Ewald};
    \node[settitle, text=orange!70!black]
      at ([yshift=-2pt]LongBox.north) {Long-Range Ewald};
  \end{scope}
 
  \node[proc] (Hamiltonian)
    at (0.20,0.805) {Build Hamiltonian\\$H_{\lambda_i\lambda'_j}(\vec k)$};
  \node[proc, output] (Diagonalise)
    at (0.52,0.805) {Diagonalise\\$\Delta E_n(\vec k),\ C_{\lambda_i}^{(n)}(\vec k)$};
  \node[proc] (Recover)
    at (0.84,0.805) {Recover symmetry partners\\$\vec k_i=\mathcal R_i\vec k,\ -\vec k$};
  \node[proc, output] (FormFactor)
    at (0.52,0.94) {Unit cell form factor\\$f_{n,\mathrm{uc}}(\vec q)$};
  \node[proc, text width=0.17\textwidth] (Phases)
    at (0.84,0.94) {Cell phases\\$e^{i\vec q\cdot\bm\tau_i}$};
  \node[proc, output] (Structure)
    at (0.20,0.94) {Dynamic structure function\\$S(\vec q,E),\ S_{\ell m}(q,E)$};
 
  \draw[arr] (CIF.east) -- ([yshift=-4pt]CrystalBox.west);
  \draw[arr] (Species.east) -- (MolGeom.west);
  \draw[arr] (MolGeom.east) -- (Geometry.west);
 
  \coordinate (GeometryBus) at ([yshift=-12pt]CrystalBox.south);
  \draw[seg] (CrystalBox.south) -- (GeometryBus);
  \draw[arr] (GeometryBus) -| (Monomer.north);
  \draw[arr] (GeometryBus) -| (Images.north);
 
  \draw[arr] (Monomer.east) -- (Images.west);
  \draw[arr] (Images.south) -- (0.74,0.245) -| (Stars.north);
  \draw[arr] (Stars.east) -- (Split.west);
  \draw[arr] (Tolerance.west) -- (Split.east);
 
  \draw[rail] (Monomer.west) --
    node[edgeLabel, above] {$\Delta E_\lambda$} (0.025,0.17)
    -- (0.025,0.805);
  \draw[arr] (Monomer.south -| TFD.north) -- (TFD.north);
  \draw[rail] (TFD.west) -- (0.025,0.305);
  \draw[arr, draw=black!65] (0.025,0.805) -- (Hamiltonian.west);
 
  \draw[rail] (Images.east) -- (0.995,0.17) -- (0.995,0.94);
  \draw[arr, draw=black!65] (0.995,0.94) -- (Phases.east);
  \draw[arr] (Phases.west) -- (FormFactor.east);
 
  \draw[seg] (Split.south) -- (0.65,0.360);
  \draw[arr] (0.65,0.360) -| (ShortBox.north);
  \draw[arr] (0.65,0.360) -| (LongBox.north);
 
  \foreach \a/\b in {SR1/SR2,SR2/SR3,LR1/LR2,LR2/LR3}
    \draw[arr] (\a.south) -- (\b.north);
 
  \draw[seg] (ShortBox.south) -- (0.28,0.745);
  \draw[seg] (LongBox.south) -- (0.72,0.745) -- (0.20,0.745);
  \draw[arr] (0.20,0.745) -- (Hamiltonian.north);
 
  \draw[arr] (Hamiltonian.east) -- (Diagonalise.west);
  \draw[arr] (Diagonalise.east) -- (Recover.west);
 
  \draw[seg] (Recover.south) -- (0.84,0.87) -- (0.52,0.87);
  \draw[arr] (0.52,0.87) -- (FormFactor.north);
  \draw[rail] (0.52,0.87) --
    node[edgeLabel, above] {$\Delta E_n(\vec k)$} (0.20,0.87);
  \draw[arr, draw=black!65] (0.20,0.87) -- (Structure.north);
  \draw[arr] (FormFactor.west) -- (Structure.east);
 
  \end{tikzpicture}%
  }
  \caption{Workflow of the \texttt{SCarFFF} crystal extension. Given a molecular crystal CIF, \texttt{SCarFFF} first determines the unique molecular species, $A,B,\dots$, in the unit cell and their coordinates, the symmetry operations, $\Lambda_i = (\mathcal{R}_i,\bm{\tau}_i)$, that map them onto their images, and the crystal geometry. The monomer form factors are then computed using the spherical method of~\cite{Blanco:2025sgv}, used to construct the Hamiltonian at a symmetry-reduced set of $\vec{k}$ points, then rephased and combined with its eigenvectors to give the unit cell form factor and structure function. See the text for more details. Boxes highlighted in lime and blue represent inputs and outputs of the code, respectively.}
  \label{fig:workflow}
\end{figure*}

The final step is to combine everything into the dynamic structure function, which proceeds in several steps. First, we construct the unit cell form factor using~\eqref{eq:ucFF} for each exciton band, $n$. At each $\vec{k}$, we order the states by increasing excitation energy, such that $n = 1$ always denotes the lowest band energy. As band energies may cross when moving across $\vec{k}$, the unit cell form factors associated with each $n$ may therefore exhibit discontinuities. These are purely due to our labelling convention, and the dynamic structure function remains invariant under relabelling. Turning the unit cell form factor into the structure functions then presents several challenges. As the structure function is a collection of weighted delta functions, it cannot be represented on an arbitrary energy grid. Instead, it must be stored as a list of excitation energies and their corresponding weights, the unit cell form factors, at each momentum point. This is a substantial amount of data, $\mathcal{O}(\mathrm{GB})$ on a $100^3\,\vec{q}$ point grid for $50$--$100$ exciton bands, scaling to $\mathcal{O}(\mathrm{TB})$ for finer grids. Additionally, this complicates the projection of the structure function onto spherical harmonic coefficients required by the partial rate matrix formalism, defined in~\eqref{eq:Slm}, as each band energy depends on direction. We overcome this by approximating the delta function with a mollifier
\begin{equation}
    \delta(x) \simeq \frac{1}{c \sigma_x}\begin{cases}
        \exp\left(-\frac{\sigma_x^2}{\sigma_x^2 - x^2}\right), &\quad  \left|\frac{x}{\sigma_x}\right| < 1, \\
        0, &\quad \left|\frac{x}{\sigma_x}\right|\geq 1,
    \end{cases}
\end{equation}
with $c \simeq 0.44399\dots$ a normalisation factor, which has no closed form in terms of elementary functions, and $\sigma_x$ the mollifier width, which in the limit $\sigma_x \to 0$ recovers the delta function exactly. This reduction can significantly reduce storage requirements, and importantly allows for the efficient computation of scattering rates through the partial rate matrix formalism. If necessary, the four-dimensional structure function can later be recovered by contracting $S_{\ell m}$ with the appropriate spherical harmonics. We show the full workflow of the crystal extension to \texttt{SCarFFF} in Figure~\ref{fig:workflow}.

\subsection{Incoherent Crystal Form Factor}
Before moving on, we briefly discuss the incoherent crystal form factor, which corresponds to the zero intermolecular interaction limit of the structure function. This can be useful when assessing the dominant effect of crystals on the directionality of the response, which is the relative orientation of molecules in the unit cell. 

In this limit, the eigenvectors are simply
\begin{equation}
    C_{\lambda_i}^{(n)}(\vec{k}) = \delta_{\lambda_i\lambda_j'}, \quad \Delta E_n(\vec{k}) = \Delta E_{\lambda'},
\end{equation}
with $\lambda_j' = (B_j,t)$ some specific image-excitation pair, and $\Delta E_{\lambda'}$ the corresponding excitation energy. The result is a set of $N$ crystal states, with $N$ the number of images of each molecule in the unit cell, that share the same energy. Consequently, scattering rates depend solely on the intensities
\begin{equation}
    I_{\lambda}(\vec{q}) = \sum_{i}|f_{\lambda}(\mathcal{R}_i^{-1} \vec{q})|^2,
\end{equation}
which can be computed directly from the monomer form factors, without the need to construct the Hamiltonian. Their angular coefficients, $I_{\lambda,\ell m}(q)$, which we define in terms of \textit{real} spherical harmonics, are found in two steps. First, we define the squared form factor coefficient satisfying
\begin{equation}
    |f_{\lambda}(\vec{q})|^2 = \sum_{\ell,m} f^2_{\lambda,\ell m}(q) Y_{\ell m}(\hat q),
\end{equation}
where we remind the reader that $Y_{\ell m}$ denotes a real spherical harmonic, which is the more natural basis for real valued functions. These are found from the unsquared coefficients using
\begin{align}
    f_{\lambda,\ell m}^2 &= \sum_{\ell_1,m_1} \sum_{\ell_2,m_2}(-1)^{m_2} \mathcal{G}_{\ell_1m_1,\ell_2 -m_2}^{\ell \mu} U_{\mu m} \notag \\
    &\times f_{\lambda,\ell_1 m_1}(q) f_{\lambda,\ell_2 m_2}^*(q),
\end{align}
where $\mu = m_1-m_2$, and $U$ is the matrix which rotates complex harmonics onto real ones, with components
\begin{equation}
    U_{\mu m} = \begin{cases}
        \frac{1}{\sqrt{2}}(\delta_{m,-\mu} - i\delta_{m\mu}), &\quad \mu < 0, \\
        \delta_{m0}, &\quad \mu = 0, \\
        \frac{(-1)^m}{\sqrt{2}} (\delta_{m\mu} + i\delta_{m,-\mu}), &\quad \mu > 0.
    \end{cases}
\end{equation}
The intensity coefficients are then
\begin{equation}\label{eq:intensityCoefficients}
    I_{\lambda,\ell m}(q) = \sum_i |\mathcal{R}_i|^\ell \sum_{m'} G_{mm'}^{(\ell)}(\widetilde{\mathcal{R}}_i) f^2_{\lambda,\ell m'}(q),
\end{equation}
with $G^{(\ell)}$ the Wigner-$G$ matrices~\cite{Lillard:2023cyy,Lillard:2026jdo}, the real-harmonic analogues of $D^{(\ell)}$, which rotate real spherical harmonics according to
\begin{equation}
    Y_{\ell m}(\widetilde{\mathcal{R}}^{-1}\hat q) = \sum_{m'} G^{(\ell)}_{mm'}(\widetilde{\mathcal{R}}) Y_{\ell m'}(\hat q).
\end{equation}
Finally, the incoherent structure function components are
\begin{equation}\label{eq:incoherentStructureFunction}
    S^{(0)}_{\ell m}(q,E) = \sum_{\lambda} I_{\lambda, \ell m}(q) \delta(E - \Delta E_\lambda).
\end{equation}
The incoherent structure function can be computed almost instantaneously once the monomer form factors are known, making it ideal for estimating the crystallisation effects on anisotropy without requiring the full crystal calculation. We therefore implement this zeroth order approximation in \texttt{SCarFFF} for screening purposes. For band energies and state mixing, the full Hamiltonian path remains mandatory.

\section{Demonstrations}
\label{sec:demonstrations}

\begin{figure*}[t]
  \centering
  \begin{subfigure}[t]{0.495\textwidth}
  \centering
    \includegraphics[width=\linewidth]{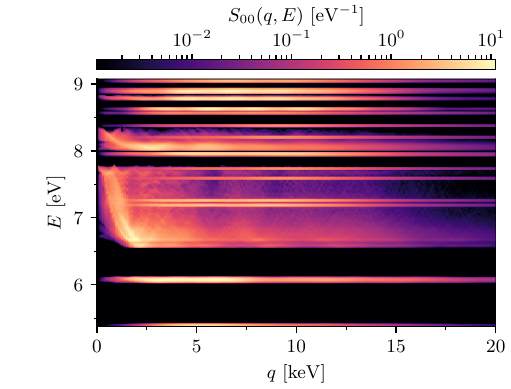}
  \end{subfigure}\hfill
  \begin{subfigure}[t]{0.495\textwidth}
  \centering
    \includegraphics[width=\linewidth]{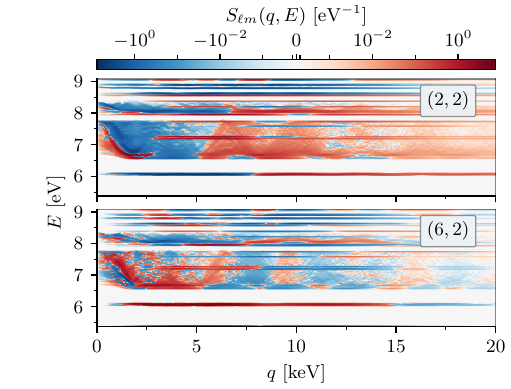}
  \end{subfigure}
  \caption{Structure function for 1,3,5-trichlorobenzene, computed on a grid with $n_q = 251$ momentum transfer points, an energy grid spacing of $0.01\,\mathrm{eV}$, Ewald truncation error $\delta_\mathrm{tot} = 10^{-4}$, conducting boundary conditions, $\epsilon_b \to \infty$, Thomas-Fermi-Dirac correction turned on, and $20$ monomer transitions, corresponding to the first $80$ exciton bands for the crystal. The left panel shows the isotropic response, $S_{00}$, whilst the right panel shows the two most dominant anisotropic modes, according to their integrated weight $\int \, dq\, \big|\int dE\, S_{\ell m}\big|$. The input CIF was taken from~\cite{Sasaki:2021CCDC2049052, tcb_paper}.}
  \label{fig:structureFunctions}
\end{figure*}

We show the structure function for the first 80 exciton bands of 1,3,5-trichlorobenzene (TCB) crystal in Figure~\ref{fig:structureFunctions}, computed on a grid of $n_q = 251$ momentum points, with an energy grid spacing of $0.01\,\mathrm{eV}$, corresponding to a mollifier width of $\sigma_E = 0.03\,\mathrm{eV}$, conducting boundary conditions, $\epsilon_b \to \infty$, and with Ewald truncation error $\delta_\mathrm{tot} = 10^{-4}$. The largest effects of the crystal corrections can be seen between $6.5$ and $7.8\,\mathrm{eV}$, corresponding to the mixing of the two bright, degenerate monomer states at $6.88 \,\mathrm{eV}$, with other states. Notably, this bright exciton band also begins at approximately $6.5\,\mathrm{eV}$, almost $0.3\,\mathrm{eV}$ lower than the monomer states from which it is formed. The same structure can be seen in the isotropic, $S_{00}$, angular mode, and the two most dominant anisotropic modes, $S_{22}$ and $S_{20}$. 

\begin{figure*}[t]
  \centering
  \begin{subfigure}[t]{0.495\textwidth}
  \centering
    \includegraphics[width=\linewidth]{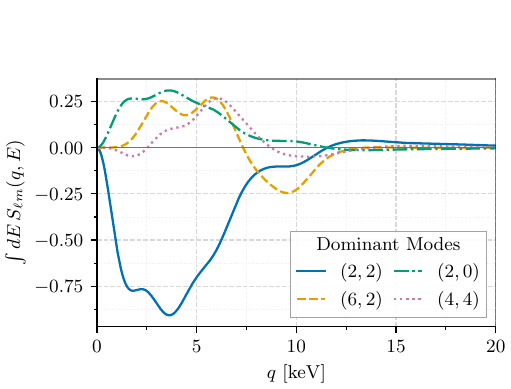}
  \end{subfigure}
  \begin{subfigure}[t]{0.495\textwidth}
  \centering
    \includegraphics[width=\linewidth]{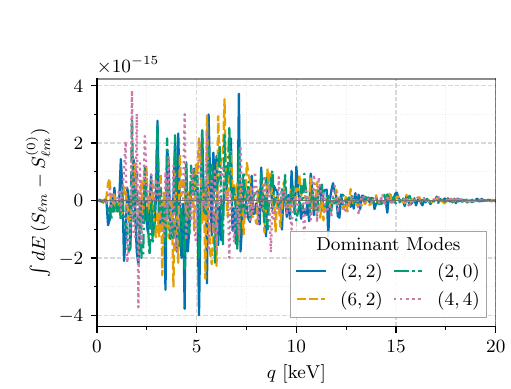}
  \end{subfigure}
  \caption{Left: Energy-integrated structure function for 1,3,5-trichlorobenzene, using the same grid as Figure~\ref{fig:structureFunctions}, showing the four anisotropic modes with the largest integrated weight, $\int \, dq\, \big|\int dE\, S_{\ell m}\big|$. Right: the difference between the incoherent structure function of~\eqref{eq:incoherentStructureFunction}, $S^{(0)}_{\ell m}$, and the structure function including crystal perturbations, $S_{\ell m}$, integrated over energies. As the interaction Hamiltonian only mixes states in energy, we expect the difference to vanish pointwise in $q$, which is demonstrated to machine precision. The input CIF was taken from~\cite{Sasaki:2021CCDC2049052,tcb_paper}.}
  \label{fig:integratedStructureFunctions}
\end{figure*}

In Figure~\ref{fig:integratedStructureFunctions} we show the same structure function integrated over energy, which is equivalent to the sum of the monomer form factors over images and transitions. As the Coulomb corrections only mix states in energy, and not in momentum transfer, these quantities should directly track the intensity coefficients given in~\eqref{eq:intensityCoefficients}. This is verified to machine precision in the right panel of Figure~\ref{fig:integratedStructureFunctions}. Consequently, from crystal symmetries alone, we might expect three surviving quadrupole ($\ell = 2$) modes to survive in its incoherent structure function, as the space group symmetry of the TCB crystal belongs to quadrupole class $\mathsf{Q}_2$~\cite{Lillard:2026jdo}. However, as the internal point group symmetry of the TCB molecule is $D_{3h}$, which belongs to the $\mathsf{Q}_1$ quadrupole class, there is just one independent angular mode. This can be seen in the right panel of Figure~\ref{fig:integratedStructureFunctions}; the appearance of both the $(\ell,m) = (2,2)$ and $(2,0)$ modes is a reference frame artifact, arising due to principal symmetry axis of the TCB molecules being misaligned with the $\hat z$ axis of the crystal. As both modes share the same shape up to an overall scaling factor, $I_{20}/I_{22} \simeq -0.3$, with $I_{\ell m} = \int dE\, S_{\ell m}$, these are in fact the same mode. The frame-independent construction that makes this immediately apparent is the covariance matrix $C_{mm'}=\int dq\,I_{2m}I_{2m'}$, whose eigenvalues $ (1,2\cdot 10^{-5},0,0,0)$ count the relative contributions from each of the independent angular modes. The small $\mathcal{O}(10^{-5})$ mode is due to departures from exact $D_{3h}$-symmetric molecular geometry in the crystal, either through imperfect experimental determination of atomic coordinates, or through small perturbations due to molecular interactions in the crystal. 

\begin{figure*}[t]
  \centering
  \begin{subfigure}[t]{0.495\textwidth}
  \centering
    \includegraphics[width=\linewidth]{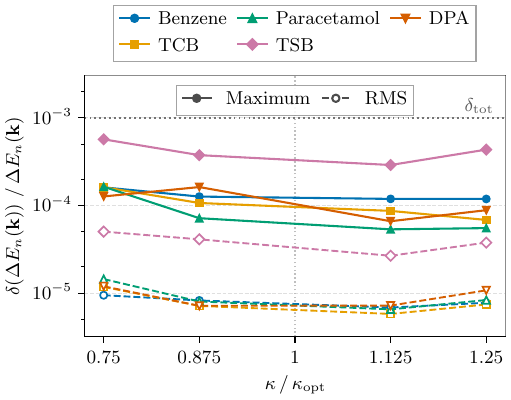}
  \end{subfigure}
  \begin{subfigure}[t]{0.495\textwidth}
  \centering
    \includegraphics[width=\linewidth]{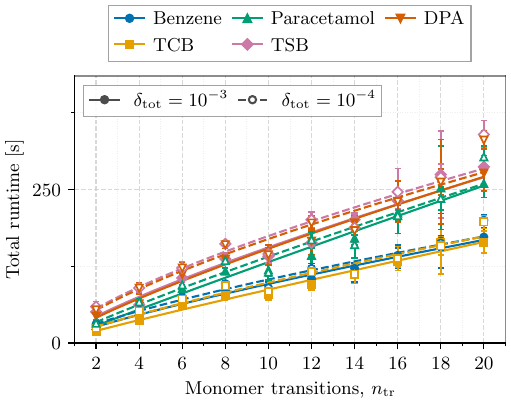}
  \end{subfigure}
  \caption{Left: maximum and root-mean-square (RMS) change in exciton band energy across all $\vec{k}$-points, with $\delta(x) \equiv |x(\kappa_\mathrm{opt}) - x(\kappa)|$, as the Ewald parameter is varied from its optimum, $\kappa_\mathrm{opt}$, on a grid with $(n_q,n_\theta,n_\phi) = (101,97,97)$, up to $q_\mathrm{max} = 20\,\mathrm{keV}$, $n_\mathrm{tr} = 12$, and $\delta_\mathrm{tot} = 10^{-3}$, for five molecular crystals with vacuum boundary conditions, $\epsilon_b = 1$. Right: total runtime as the number of monomer transitions and Ewald truncation error, $\delta_\mathrm{tot}$, are varied, including the Thomas-Fermi-Dirac correction and using the same grid and settings as Figures~\ref{fig:structureFunctions} and~\ref{fig:integratedStructureFunctions}. The central points and uncertainties on each point are the mean and standard deviation over three runs, respectively. The crystal CIFs are taken from~\cite{Bujak:2018CCDC1843297, Islam:2022CCDC2150842, dpantr_paper, Deere:2022CSDCommunication, Sasaki:2021CCDC2049052, tcb_paper, Li:2021CCDCcc28bj38, tsb_paper}.}
  \label{fig:fiveMols}
\end{figure*}

In the left panel of Figure~\ref{fig:fiveMols} we show the fractional change in band energies under varying the Ewald parameter from $0.75 \to 1.25$ of its optimum value for efficiency, $\kappa_\mathrm{opt}$, for five molecules: benzene, paracetamol, 9,10-diphenylanthracene (DPA), TCB, and trans-stilbene, with CIFs taken from~\cite{Bujak:2018CCDC1843297, Islam:2022CCDC2150842, dpantr_paper, Deere:2022CSDCommunication, Sasaki:2021CCDC2049052, tcb_paper, Li:2021CCDCcc28bj38, tsb_paper}. For each, we use a grid of $(n_q,n_\theta,n_\phi) = (101,97,97)$, up to $q_\mathrm{max} = 20\,\mathrm{keV}$, $n_\mathrm{tr} = 12$, $\delta_\mathrm{tot} = 10^{-3}$, $\ell_\mathrm{max} = 24$, and vacuum boundary conditions, $\epsilon_b = 1$, such that the result includes contributions from the form factor dipole terms. For these computations, the grid and transition count were deliberately chosen smaller, as deviating significantly from the optimal Ewald parameter at constant truncation error drastically increases the computational cost. Importantly, across all five molecular crystals considered, the both the maximum and root-mean-square (RMS) fractional change in band energies across $\vec{k}$-points sit well below the Ewald truncation error, indicating that the results do not depend on the choice of the unphysical Ewald parameter. 

The right panel of Figure~\ref{fig:fiveMols} shows the structure function computation time for the same five molecules, with the same grid and settings used in Figures~\ref{fig:structureFunctions} and~\ref{fig:integratedStructureFunctions}, for Ewald truncation errors $\delta_\mathrm{tot} = 10^{-3}$ and $10^{-4}$, and as a function of the number of monomer transitions considered. All calculations were run three times on 24 cores of an AMD EPYC 9634 CPU, and the timings exclude the TD-DFT calculation, which is not the focus of the present work. However, for reference, this is typically one to two minutes per crystal on a modern data centre GPU. Owing to the Ewald split optimisation, the runtime scales as roughly $n_\mathrm{tr}^{0.85}$ at $\delta_\mathrm{tot} = 10^{-3}$, falling to around $n_\mathrm{tr}^{0.75}$ for $\delta_\mathrm{tot} = 10^{-4}$. This is significantly more optimistic than the asymptotic quadratic scaling with the number of transitions suggested by the cost coefficients in Appendix~\ref{app:ewaldParameter}, as the work is reorganised accordingly between real and reciprocal space to minimise computational cost. Similarly, we see very favourable scaling as the Ewald truncation error is decreased from $10^{-3}$ to $10^{-4}$, with the average runtime increasing by $\sim 10\%$ across all molecules and transition counts considered. We also note that the time to apply the TFD correction ranged from $0.6$ - $3.5\%$ of the full runtime for each molecule at $\delta = 10^{-4}$, with a mean of $1.7\%$. Given its importance, discussed at length in Appendix~\ref{app:tfd}, and the fact that it is essentially free in terms of computation cost, we strongly suggest that TFD correction is included at all times.

\begin{figure*}[t]
  \centering
  \begin{subfigure}[t]{0.495\textwidth}
  \centering
    \includegraphics[width=\linewidth]{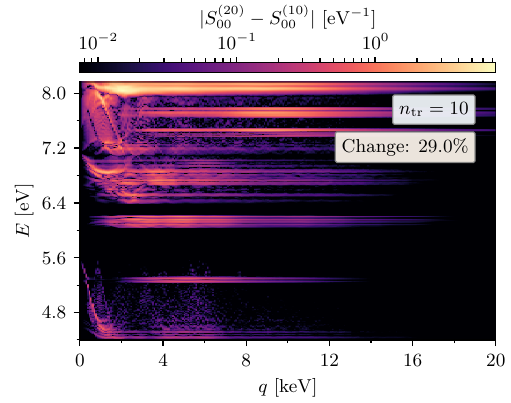}
  \end{subfigure}
  \begin{subfigure}[t]{0.495\textwidth}
  \centering
    \includegraphics[width=\linewidth]{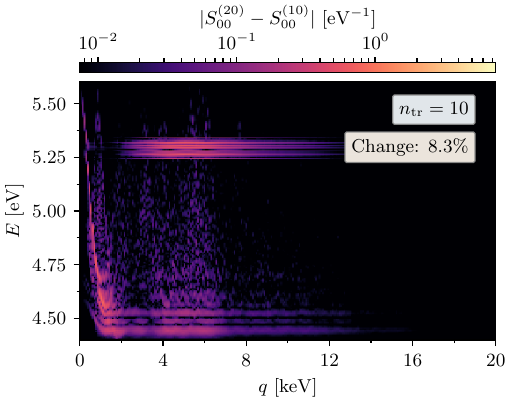}
  \end{subfigure}
  \caption{Left: absolute difference between the isotropic structure function mode for trans-stilbene (TSB) computed with ten monomer transitions, $S_{00}^{(10)}$, and with twenty, $S_{00}^{(20)}$. ``Change'' refers to the difference in the total integrated power, $\int dq \, dE \, |S^{(20)}_{00} - S_{00}^{(10)}|/\int dq\,dE \,S^{(20)}_{00}$. Right: the same quantity, zoomed to the low energy features below $E = 5.6\,\mathrm{eV}$. Both plots use the same grid and settings as Figures~\ref{fig:structureFunctions} and~\ref{fig:integratedStructureFunctions}, and the TSB crystal CIF is taken from~\cite{Li:2021CCDCcc28bj38, tsb_paper}.}
  \label{fig:convergence}
\end{figure*}

Finally, in Figure~\ref{fig:convergence} we show the difference in the isotropic mode of the TSB structure function mode computed with $n_\mathrm{tr} = 10$ and $n_\mathrm{tr} = 20$, otherwise using the same settings as in Figures~\ref{fig:structureFunctions} and~\ref{fig:integratedStructureFunctions}. Across the full energy range, the two structure functions differ by $29.0\%$ in their integrated powers, with the bulk of the difference above $6 \,\mathrm{eV}$. Below $5.6\,\mathrm{eV}$, where the majority of the low energy features lie, the difference is just $8.3\%$. This is to be expected, as states more separated in energy tend to mix less, such that the lowest energy features in the structure function converge fastest as more states are added to the calculation. The relative difference below $5.6\,\mathrm{eV}$ drops to $(7.1\%, 5.0\%, 3.8\%, 2.6\%)$ for $n_\mathrm{tr} = (12,14,16,18)$.

In practice, this suggests that $n_\mathrm{tr}$ should be chosen such that the monomer spectrum extends comfortably above the top of the energy region of interest, and that convergence should be checked by adding more states. Bright states, those with large oscillator strengths, have the largest mixing, and so should always be included if they lie just above the region of interest. As the runtime grows sublinearly with $n _\mathrm{tr}$, increasing the number of monomer states should not make calculations intractable, but can considerably improve convergence. 

\section{Conclusions}
\label{sec:conclusions}

Organic molecular crystals are among the most promising targets for the directional detection of light dark matter, but their scattering response can differ significantly from their constituent molecules. Crystal symmetries superimpose individual molecular form factors, potentially leading to a more isotropic response, whilst intermolecular Coulomb interactions delocalise excitations across molecules and give rise to exciton band structure. In this work, we have developed a Frenkel exciton model for molecular crystal states that accounts for both crystal symmetries and direct intermolecular Coulomb interactions, and, through a Thomas-Fermi-Dirac correction, the nonadditive kinetic and exchange energies of the crystal. These are now included in the \texttt{SCarFFF} package, which efficiently computes the associated dynamic structure functions. Starting from a Crystallographic Information File (CIF), and the TD-DFT output for each molecular species in the crystal, \texttt{SCarFFF} computes the molecular form factors and constructs the crystal Hamiltonian at each crystal momentum, which is then diagonalised to yield the exciton band energies and state mixing coefficients. These ingredients are then combined to form the spherical harmonic coefficients of the dynamic structure function, which can be used directly in the partial rate matrix formalism to give entire sky maps of DM scattering rates.  

Our method is made particularly efficient by making use of several techniques. First, by making use of the efficient form factor machinery of \texttt{SCarFFF}, the six-dimensional real-space Coulomb integrals over orbitals can be reduced to one-dimensional radial integrals over spherical form factors coefficients in momentum space. Exploiting the properties of these coefficients under rotations of the molecules additionally allows us to reuse a single form factor per molecular species in the crystal, rather than one per copy of the molecule in the unit cell. Second, we make use of Ewald summation, which splits the conditionally convergent sum over crystal cells into short and long range terms, with the latter evaluated in reciprocal space. By carefully tuning the split, we are able to compute the first 80 exciton bands for each of several molecular crystals in approximately $2$-$5$ minutes per material on 24 CPU cores, with a runtime that scales sublinearly in the number of bands computed. Finally, we make extensive use of the symmetries of the crystal to minimise the number of independent crystal momentum points at which the Hamiltonian matrix needs to be constructed, reducing the total work by roughly the point group order of the crystal. Our code is implemented in a combination of Python and Julia, and is  publicly available at
\begin{align*}
    \texttt{https://github.com/jdshergold/SCarFFF}
\end{align*}

To ensure the accuracy of our results, we have verified that the band energies are independent of the unphysical Ewald parameter for all systems considered, and that the energy-integrated structure function coefficients reproduce the incoherent sum of rotated monomer intensities to machine precision, which follows immediately from noting that Coulomb interactions can only redistribute spectral weight in energy, and not in momentum transfer. We have further validated the Thomas-Fermi-Dirac correction against an explicit TD-DFT dimer correction for benzene, and demonstrated that it reproduces the correct state energies to within $0.12\,\mathrm{eV}$, where direct Coulomb interactions alone underestimate the same states by almost $2\,\mathrm{eV}$.

We have demonstrated, however, that the energy-resolved response can differ substantially from that of the isolated molecule. In 1,3,5-trichlorobenzene, for example, the first bright exciton band begins almost $0.3\,\mathrm{eV}$ below the lowest energy monomer state, from $6.8\,\mathrm{eV}$ to $6.5\,\mathrm{eV}$. This suggests that DM approximately $5\%$ lighter can excite a molecular crystal than the incoherent structure function would otherwise lead us to believe, demonstrating that intermolecular interactions are necessary for setting accurate constraints. 

Together with the partial rate matrix formalism, \texttt{SCarFFF} and the methods presented in this work provide a complete pipeline from a CIF to a directional scattering rate in a handful of minutes. This paves the way for systematic, high-throughput screening of molecular crystals for optimal directional DM detector targets. 

\section*{Acknowledgements}
B.L. and J.D.S. thank the CERN-TH group for their warm hospitality whilst working on this manuscript. We additionally thank Megan Hott, Yonatan Kahn, and Juri Smirnov for helpful comments on the manuscript. J.D.S. gratefully acknowledges support from the UK Research and Innovation Future Leader Fellowship MR/Y018656/1. We also wish to acknowledge the use of the EPSRC funded Physical Sciences Data Infrastructure (PSDI) hosted by the University of Southampton and STFC under grant numbers EPSRC grants EP/X032701/1, EP/X032663/1 and EP/W032252/1.

\appendix

\section{Electron Densities}
\label{app:densities}
In this appendix we discuss the construction of the different densities required for our crystal calculations within the framework of density functional theory (DFT), and linear response time-dependent DFT (TD-DFT). In what follows, TD-DFT will always refer to the linear response formalism. 

In TD-DFT, electron-hole pairs are represented by \textit{quasibosons}. The quasiboson creation and annihilation operators for state $s$ are
\begin{align}
    \hat Q^{(s)\dagger} &= \sum_{\sigma,\tau}\sum_{i,a} \left[X_{ia;\sigma\tau}^{(s)} \hat\Gamma_{i\sigma,a\tau}- Y_{ia;\sigma\tau}^{(s)} \hat \Gamma_{a\tau,i\sigma}\right], \\
    \hat Q^{(s)} &= \sum_{\sigma,\tau}\sum_{i,a} \left[X_{ia;\sigma\tau}^{(s)*} \hat\Gamma_{a\tau,i\sigma}  - Y_{ia;\sigma\tau}^{(s)*} \hat\Gamma_{i\sigma,a\tau}\right], 
\end{align}
where $X$ and $Y$ are the forward and backward amplitudes, found by solving the Casida equation~\cite{Casida:1995}, $i$ and $a$ denote the occupied and virtual orbitals, respectively, whilst $\sigma,\tau \in \{\alpha,\beta\}$ denote the two electron spin channels. The operator $\hat{\Gamma}_{i\sigma,a\tau} = \hat a^{\dagger}_{a\tau} \hat{a}_{i\sigma}$ is defined in terms of one-electron creation and annihilation operators, and consequently removes one electron of spin $\sigma$ from occupied orbital $i$, and creates one in virtual orbital $a$ with spin $\tau$. The quasiboson operators act on the ground and excited states according to
\begin{equation}
    \ket{s} = \hat Q^{(s)\dagger} \ket g, \qquad \ket{g} = \hat Q^{(s)} \ket{s},
\end{equation}
Here $\ket{g}$ is the $N$-electron Kohn--Sham ground state and $\ket{s}$ is the $N$-electron excited state of the same molecule, so that all states in this appendix are many-body states and the one-electron content enters only through the orbitals $\psi_p$ and the operators $\hat\Gamma_{pq,\sigma}$. The commutator of quasiboson operators satisfies
\begin{equation}
    \braket{g|[\hat Q^{(s)}, \hat Q^{(t)\dagger}]|g} = \delta_{st}.
\end{equation}

As we only consider singlet--singlet transitions in this work, it is sufficient to work with restricted Kohn-Sham DFT (RKS), in which there are no spin flips, and the two spin channels have the same forward and backward amplitudes:
\begin{equation}
    X_{ia;\sigma\tau}^{(s)} = X_{ia;\sigma\sigma}^{(s)} \delta_{\sigma\tau}, \qquad X_{ia;\alpha\alpha}^{(s)} = X_{ia;\beta\beta}^{(s)} \equiv X_{ia}^{(s)},
\end{equation}
such that the overall normalisation is
\begin{equation}
    2\sum_{ia}\left(|X_{ia}|^2 - |Y_{ia}|^2\right) = 1.
\end{equation}
It is also convenient to introduce a combined index for both the occupied and virtual orbitals, which we denote $p,q,\dots \in \{i,a\}$. This allows us to work in terms of the amplitude block matrix,
\begin{equation}
    Z^{(s)} = \begin{pmatrix}
        0 & X^{(s)} \\
        -Y^{(s)T} & 0
    \end{pmatrix},
\end{equation}
and the one-body operator
\begin{equation}
    \hat \Gamma_{\sigma}[M] = \sum_{\sigma} M_{pq} \hat\Gamma_{pq,\sigma},
\end{equation}
in terms of which the quasiboson operators read
\begin{equation}
    \hat Q_s^\dagger =\sum_{\sigma} \hat \Gamma_{\sigma}[Z^{(s)}],  \qquad  \hat Q_s = \sum_{\sigma} \hat \Gamma_{\sigma}[ Z^{(s)\dagger}],
\end{equation}
with $\hat \Gamma_{pq,\sigma} \equiv \hat \Gamma_{p\sigma,q\sigma}$. Using the anticommutation relations of the creation and annihilation operators, we find that the one-body operators satisfy the useful commutation relation
\begin{equation}
     \left[\hat \Gamma_{\sigma}[M], \hat \Gamma_{\tau}[N]\right] = \delta_{\sigma\tau} \hat \Gamma_{\sigma}\big[[N,M]\big],
\end{equation}
such that commutators of one-body operators reduce to matrix commutators. We also note that the operators $\hat \Gamma_{pq,\sigma}$ can themselves be written as one-body operators, 
\begin{equation}
    \hat \Gamma_{pq,\sigma} = \hat\Gamma_\sigma[E^{pq}], \qquad (E^{pq})_{rs} = \delta_{pr} \delta_{qs},  
\end{equation}
such that the matrix $E^{pq}$ has just one non-zero element in the slot $p^\mathrm{th}$ row and $q^\mathrm{th}$ column. Any matrix can therefore be decomposed as $M = \sum_{p,q} M_{pq} E^{pq}$, such that the ground-state expectation value of any one-body operator is given by
\begin{align}
    \braket{g|\hat \Gamma_\sigma[M]|g} &= \sum_{p,q} M_{pq}  \braket{g|\hat \Gamma_\sigma[E^{pq}]|g} \notag \\
    &= \sum_{p,q} M_{pq} \delta_{pq} \delta_{p \in i} \notag \\
    & = \operatorname{Tr}(M I_o), 
\end{align}
for both spin channels, where the Kronecker deltas in the second line follow from the fact that only occupied orbitals are filled in the ground state. This is equivalently encoded by the matrix
\begin{equation}
    I_o = \begin{pmatrix}
        \mathbb{I} & 0 \\
        0 & 0
    \end{pmatrix}.
\end{equation}
Finally, we note that
\begin{equation}
    \operatorname{Tr}(E^{pq} M) = M_{qp}.
\end{equation}
Making extensive use of these trace and commutation relations will trivialise what follows. 

For the calculations considered in Section~\ref{sec:implementation}, we require three distinct densities. These are the ground-state density, $n$, the transition densities from the ground state, $\Phi^{g\to s}$, whose Fourier transforms are the form factors of~\cite{Blanco:2025sgv}, and the transition densities between excited states, $\Phi^{t \to s}$, which for $s = t$ reduce to the excited-state density and enter $D$ only through the difference $\Phi^{s\to s} - n$. Each requires the electron density operator
\begin{align}
    \hat n(\vec{r}) &= \sum_\sigma \hat \Psi_\sigma^\dagger(\vec{r}) \hat\Psi_\sigma(\vec{r})\notag, \\ &=\sum_{p,q} \psi^*_q(\vec{r}) \psi_p(\vec{r}) \sum_{\sigma}\hat\Gamma_{pq,\sigma},
\end{align}
with $\hat \Psi$ the non-relativistic electron field operator, and $\psi_p(\vec{r})$ a molecular orbital wavefunction, which can be expressed in a basis of atomic orbitals, $\phi_\mu(\vec{r})$ as
\begin{equation}
    \psi_p(\vec{r}) = \sum_{\mu} \mathsf{C}_{\mu p} \phi_\mu(\vec{r}),
\end{equation}
with $C$ the combined matrix of occupied and virtual orbital coefficients, $\mathsf{C} = (\mathsf{C}_o\ \mathsf{C}_v)$. Every density is then an overlap of the form
\begin{align}
    n^{\mathsf{I}\mathsf{F}}(\vec{r}) &= \braket{\mathsf{F}|\hat n(\vec{r})|\mathsf{I}} \notag \\
    &=  \sum_{\mu,\nu,\sigma} \phi^*_\nu(\vec{r}) \phi_\mu(\vec{r})\sum_{p,q} \mathsf{C}^{*}_{\nu q} \mathsf{C}_{\mu p} \gamma_{pq,\sigma}^{\mathsf{I}\mathsf{F}} \notag \\
    &= \sum_{\mu,\nu,\sigma} \phi^*_\nu(\vec{r}) \phi_\mu(\vec{r}) T^{\mathsf{I}\mathsf{F}}_{\mu\nu,\sigma}, \label{eq:nIF} \\
    \gamma^{\mathsf{I}\mathsf{F}}_{pq,\sigma} &= \braket{\mathsf{F}| \hat\Gamma_{\sigma}[E^{pq}]|\mathsf{I}},
\end{align}
with $\mathsf{I},\mathsf{F} \in \{g,s,t\}$. The density matrix, $T^{\mathsf{I}\mathsf{F}}_{\mu\nu,\sigma}$, is the only object that differs between densities
Consequently, the Fourier transforms of the atomic orbital products, $\phi^*_\nu(\vec{r})\phi_\mu(\vec{r})$, need only be computed once, after which the form factor of each density follows by contracting with the appropriate density matrix, $T^{\mathsf{I}\mathsf{F}}_{\mu\nu,\sigma}$. This also offers a significant speedup over the original method presented in~\cite{Blanco:2025sgv}, in which the atomic orbital products were unnecessarily recomputed for each transition. 

The density matrix for the ground state is the simplest, and follows from
\begin{equation}
    \gamma^{gg}_{pq,\sigma}= (I_o)_{pq},
\end{equation}
that is, $\gamma^{gg}$ is only non-zero when both $p$ and $q$ label occupied orbitals, and is independent of spin. This leads immediately to
\begin{equation}
    T^{gg}_{\sigma} = \mathsf{C}_o \mathsf{C}_o^\dagger.
\end{equation}

For the transition densities, we instead have
\begin{align}
    \gamma^{gs}_{pq,\sigma} &= \sum_\tau\braket{g|\left[\hat\Gamma_\tau[Z^{(s)\dagger}],\hat \Gamma_{\sigma}[E^{pq}]\right]|g} \notag \\
    &= \operatorname{Tr}\left([E^{pq},Z^{(s)\dagger}]I_o\right) \notag\\
    &= [I_o,Z^{(s)^*}]_{pq},
\end{align}
where the last line follows from using the cyclicity and linearity of the trace. It follows that
\begin{equation}
    T^{gs}_{\sigma} = \left[\mathsf{C}_oX^{(s)*}\mathsf{C}_v^\dagger + \mathsf{C}_vY^{(s)\dagger}\mathsf{C}_o^\dagger\right],
\end{equation}
once again independent of spin.

Finally, we need the transition density between two excited states, $\gamma^{ts}$, whose coefficients take the form
\begin{align}
        \gamma^{ts}_{pq,\sigma} &= \braket{g|\hat Q^{(s)} \hat\Gamma_{\sigma}[E^{pq}]\hat Q^{(t)\dagger}|g} \notag\\
        &= \delta_{st} \gamma^{gg}_{pq,\sigma} + \operatorname{Tr}\left(\left[\left[Z^{(s)^\dagger},E^{pq}\right],Z^{(t)}\right]I_o\right) \notag\\
        &= \delta_{st} \gamma^{gg}_{pq,\sigma} + \left[Z^{(s)*},\left[I_o,Z^{(t)T}\right]\right]_{pq},
\end{align}
where we explicitly write $I_o = \gamma^{gg}_\sigma$ for the first term to make the cancellation of the ground state density term in transition-diagonal entries of $D$, defined in~\eqref{eq:rawD}, readily apparent.
The corresponding density matrix is
\begin{align}
    T_\sigma^{ts} &= \delta_{st} T_\sigma^{gg} +\mathsf{C}_vB^{(ts)}\mathsf{C}_v^\dagger - \mathsf{C}_o A^{(ts)}\mathsf{C}_o^\dagger, \\
    A^{(ts)} &= X^{(s)*}X^{(t)T} + Y^{(t)}Y^{(s)\dagger}, \\
    B^{(ts)} &= X^{(t)T}X^{(s)*} + Y^{(s)\dagger}Y^{(t)},
\end{align}
which is everything that we need to compute the form factors for the crystal corrections. As none of the density matrices depend on spin, the spin sum appearing in~\eqref{eq:nIF} contributes a global factor of 2 to each density.

\section{Direct Coulomb Interaction}
\label{app:directCoulomb}
In this appendix we derive the Coulomb potential for our system of molecules. Neglecting exchange, the potential contains only the direct term
\begin{equation}
    \hat{V}_\mathrm{int} = \frac{1}{2}\sum_{\gamma} \sum_{\gamma' \neq \gamma} \hat V_{\gamma\gamma'},
\end{equation}
where the sums run over all sites in the crystal, and
\begin{equation}\label{eq:coulombOperator}
    \hat V_{\gamma\gamma'} = \alpha_\mathrm{EM} \iint \frac{\hat \varrho_\gamma(\vec{r}) \hat\varrho_{\gamma'}(\vec{r'})}{|\vec{r} - \vec{r}'|} d^3r\,d^3r',
\end{equation}
represents the Coulomb integral between molecules at sites $\gamma$ and $\gamma'$, with $\alpha_\mathrm{EM}$ the fine-structure constant. The signed charge density operator accounts for both the electron and nuclear charges, and takes the form
\begin{equation}
    \hat \varrho_\gamma(\vec{r}) = \sum_{I \in \gamma} Z_I \delta(\vec{r} - \vec{R}_I) - \hat{n}_\gamma(\vec{r}),
\end{equation}
with $Z_I$ the nuclear charge of atom $I$ of the molecule at site $\gamma$, located at position $\vec{R}_I$, and $\hat n_\gamma(\vec{r})$ the electron density operator. 

We now evaluate the matrix element $V_{\lambda_i\lambda_j'}$, defined in~\eqref{eq:Vllp}, with $\lambda_{i} = (A_i,s)$ and $\lambda_j' = (B_j,t)$ the excitations at sites $\alpha = (\vec{0},A_i)$ and $\beta = (\Delta\vec{R},B_j)$, respectively. It is convenient to expand the interaction operator into those involving site $\alpha$ from those between the remaining molecules, as
\begin{equation}\label{eq:splitCoulombSum}
    \hat V_{\mathrm{int}} = \sum_{\gamma \neq \alpha} \hat V_{\alpha\gamma} + \frac{1}{2}\sum_{\gamma \neq \alpha} \sum_{\gamma' \neq \gamma,\alpha}\hat V_{\gamma\gamma'}.
\end{equation}
There are then two possibilities. The simplest is that the two excitations live on different molecules, $\beta \neq \alpha$. In this case, only terms featuring $\hat V_{\alpha\beta}$ survive in the sums, as all other terms will feature either of the vanishing overlaps $\braket{s_\alpha|g_\alpha}$ or $\braket{g_\beta|t_\beta}$. The ground-state energy subtraction term likewise vanishes, as the two Frenkel states are orthogonal and have no operator linking them. Consequently, we find
\begin{equation}
    V_{\lambda_i \lambda_j'}^{(\alpha \neq \beta)}(\Delta \vec{R}) = (s_\alpha g_\beta|g_\alpha t_\beta),
\end{equation}
where we have introduced the shorthand for the Coulomb matrix element
\begin{equation}
    (s_\alpha g_\alpha|g_\alpha t_\beta) \equiv \braket{s_\alpha g_\alpha|\hat V_{\alpha\beta}|g_\alpha t_\beta}.
\end{equation}
Instead, if the two excitations reside on the same molecule, $\alpha = \beta$, then $\Delta\vec{R} = \vec{0}$, whilst the second term in~\eqref{eq:splitCoulombSum} features the overlap $\braket{s_\alpha|t_\alpha} = \delta_{st}$, leaving
\begin{align}
    \braket{\vec{0},\lambda_i|\hat V_\mathrm{int}|\vec{0},\lambda_j'} &= \sum_{\gamma\neq \alpha} (s_\alpha g_\gamma|t_\alpha g_\gamma) \notag\\
    &+ \frac{\delta_{st}}{2}\sum_{\gamma \neq \alpha} \sum_{\gamma' \neq \gamma,\alpha} (g_\gamma g_{\gamma'}|g_{\gamma} g_{\gamma'}).
\end{align}
Finally, to form $V_{\lambda_i\lambda_j'}$ for the same-molecule terms we need to subtract away the contribution of the intermolecular interactions to the ground-state energy, $\delta_{\Delta\vec{R},0} \delta_{st}E_{G,\mathrm{int}}$, with
\begin{align}
    E_{G,\mathrm{int}} &= \sum_{\gamma\neq \alpha} (g_\alpha g_\gamma|g_\alpha g_\gamma) \notag\\
    &+ \frac{1}{2}\sum_{\gamma \neq \alpha} \sum_{\gamma' \neq \gamma,\alpha} (g_\gamma g_{\gamma'}|g_{\gamma} g_{\gamma'}).
\end{align}
This leaves, for the same-molecule terms
\begin{align}
    V_{\lambda_i\lambda_j'}^{(\alpha = \beta)}(\vec{0}) = \sum_{\gamma \neq\alpha}\bigg[(s_\alpha g_\gamma|t_\alpha g_\gamma)-\delta_{st} (g_\alpha g_\gamma|g_\alpha g_\gamma)\bigg].
\end{align}
Combining both cases, we are left with
\begin{equation}
    V_{\lambda_{i}\lambda_{j}'}(\Delta\vec{R}) = \delta_{\Delta\vec{R},\vec{0}} D_{\lambda_{i} \lambda_j'} + J_{\lambda_i \lambda_j'}(\Delta \vec{R}), 
\end{equation}
where we have defined
\begin{align}
    D_{\lambda_i\lambda_j'} &= \delta_{A_i B_j}\sum_{\gamma \neq\alpha}\bigg[(s_\alpha g_\gamma|t_\alpha g_\gamma)\notag\\
    &\hspace{1.6cm}-\delta_{st} (g_\alpha g_\gamma|g_\alpha g_\gamma)\bigg], \\
    J_{\lambda_i\lambda_j'}(\Delta\vec{R}) &= (1-\delta_{\alpha\beta}) (s_\alpha g_\beta|g_\alpha t_\beta).
\end{align}
Before continuing, it is worth commenting on the physical significance of each of these terms. The diagonal elements of $D$, in which the two terms combine into the difference density, shift the excitation energies through the electrostatic background of the surrounding ground-state molecules, whilst its off-diagonal elements mix excitations on the same molecule. The remaining term, $J$, mixes excitations on different molecules.

We now define the site-specific monomer densities
\begin{align}
    n_\alpha(\vec{r}) &= \braket{g_\alpha|\hat n_{\alpha}(\vec{r})|g_\alpha},\\
    \Phi^{g \to s}_\alpha(\vec{r}) &= \braket{s_\alpha|\hat n_\alpha(\vec{r})|g_\alpha},\\
    \Phi^{s \to t}_\alpha(\vec{r}) &= \braket{t_\alpha|\hat n_\alpha(\vec{r})|s_\alpha}, \\
    \xi_\alpha(\vec{r}) &= n_{\alpha}(\vec{r}) - \sum_{I \in \alpha} Z_I \delta^{(3)}(\vec{r} - \vec{R}_I),
\end{align}
which denote, in turn, the ground-state electron density, the transition densities from the ground state to excited state $s$, and from excited state $s$ to $t$, respectively, and finally the net charge density for the ground state. In terms of these quantities, the $D$ and $J$ terms read
\begin{align}
    D_{\lambda_i\lambda_j'} &= \delta_{A_iB_j} \sum_{\gamma\neq \alpha} \mathcal{V}\left[\Phi_\alpha^{t\to s}-\delta_{st} n_\alpha, \xi_\gamma\right], \label{eq:rawD} \\
    J_{\lambda_i\lambda'_j}(\Delta\vec{R}) &= (1-\delta_{\alpha\beta})\mathcal{V}\left[\Phi_\alpha^{g\to s}, \Phi^{g \to t}_\beta\right], \label{eq:rawJ}
\end{align}
where we have introduced the Coulomb integral between two charge densities $f$ and $g$
\begin{equation}
    \mathcal{V}[f,g] = \alpha_\mathrm{EM} \iint d^3r \,d^3r'\, \frac{f(\vec{r})g^*(\vec{r})}{|\vec{r} - \vec{r}'|}.
\end{equation}
The construction of these densities from our TD-DFT outputs is discussed in Appendix~\ref{app:densities}.

\section{Thomas-Fermi-Dirac Correction}
\label{app:tfd}
\begin{figure*}[t]
  \centering
  \begin{subfigure}[t]{0.495\textwidth}
  \centering
    \includegraphics[width=\linewidth]{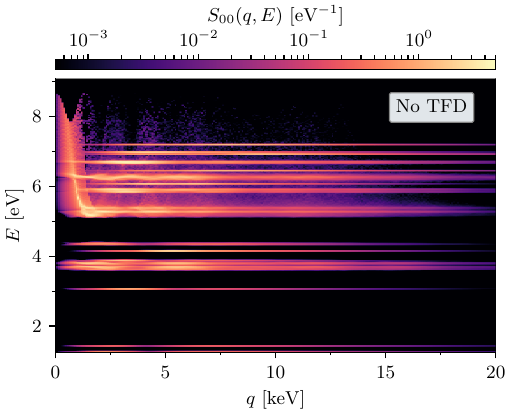}
  \end{subfigure}
  \begin{subfigure}[t]{0.495\textwidth}
  \centering
    \includegraphics[width=\linewidth]{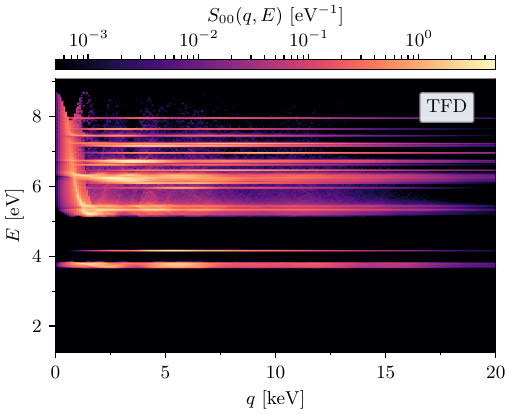}
  \end{subfigure}
  \caption{Structure function for anthracene, using the def2-TZVPD basis set, and otherwise the same settings as Figure~\ref{fig:structureFunctions}. In the left panel we turn off the Thomas-Fermi-Dirac correction, and keep it on for the right. The anthracene crystal CIF is taken from~\cite{Malecki:2014CCDC950158}.}
  \label{fig:tfd}
\end{figure*}
In this appendix we discuss the Thomas-Fermi-Dirac (TFD) correction used to estimate the nonadditive kinetic energy of the crystal, along with the contribution to the excitation energies from exchange. For a spin-summed, unpolarised electron density $n(\vec{r})$, the TFD energy functional is
\begin{align}
    F[n] &= \int d^3r\, f_\mathrm{TFD}(n(\vec{r})), \\
    f_\mathrm{TFD}(n) &= \frac{3}{10 m_e} (3\pi^2)^\frac{2}{3} n^\frac{5}{3} - \frac{3\alpha_\mathrm{EM}}{4}\left(\frac{3}{\pi}\right)^\frac{1}{3} n^\frac{4}{3},
\end{align}
where the first term is the kinetic energy, and the second term is the exchange energy. For the crystal with total electron density $n_\mathrm{tot}= \sum_\gamma n_\gamma$, the total TFD energy is therefore
\begin{equation}\label{eq:total_functional}
    F[n_\mathrm{tot}] = F[n_\alpha] + F[n_\mathrm{env,\alpha}] + F_\otimes[n_\alpha,n_\mathrm{env,\alpha}],
\end{equation}
where $n_{\mathrm{env,\alpha}} = n_\mathrm{tot}-n_\mathrm{\alpha}$ is the electron density of the molecules surrounding the molecule at site $\alpha = (\vec{0},A_i)$. The isolated monomer energies computed in the TD-DFT step already account for the kinetic and exchange effects for the active molecule, $\alpha$, whilst the background energy is constant as the active molecule is excited. Consequently, we are interested in the third term of~\eqref{eq:total_functional}, which arises due to the nonlinearity of the TFD functional in the electron density, and which would otherwise be absent in a direct-Coulomb-only model. The corresponding potential experienced by $\alpha$ is therefore found by taking the functional derivative of the nonadditive term with respect to the active density, leading to
\begin{equation}
    v_{\otimes,\alpha}(\vec{r}) = f'_\mathrm{TFD}(n_\mathrm{tot})-f'_\mathrm{TFD}(n_\alpha),
\end{equation}
with the primes denoting ordinary derivatives of functions with respect to their arguments. The TFD potential operator is therefore
\begin{equation}
    \hat V_\otimes = \sum_\gamma \int d^3r \, v_{\otimes,\gamma}(\vec{r}) \hat n_\gamma(\vec{r}),
\end{equation}
which, unlike the direct Coulomb operator given in~\eqref{eq:coulombOperator}, does not contain the nuclear densities that are unaffected by electron density overlap within our model. Following the same steps as in Appendix~\ref{app:directCoulomb} and taking care to subtract the ground state perturbation due to $\hat V_\otimes$, we find the contribution
\begin{equation}
    D_{\otimes,\lambda_i \lambda_j'}= \delta_{A_i B_j'} \int d^3r \, v_{\otimes,\alpha} \left[\Phi^{t\to s}_\alpha-\delta_{st} n_{\alpha}\right],
\end{equation}
where all functions in the integrand are evaluated at position $\vec{r}$, and $\lambda_{j}' = (B_j,t)$ corresponds to the excitation $t$ of the monomer at site $B_j$.

We immediately see that this correction has the desired form. In the absence of significant electron density overlap between the active molecule and the environment, $v_{\otimes,\alpha}(\vec{r}) \to 0$ near $\alpha$, whilst the difference density tends to zero far from $\alpha$. The result is a very small contribution to the total Hamiltonian from $D_\otimes$ for compact excitations, such as $\pi$-$\pi^*$ transitions. Conversely, when the two regions have significant overlap, $D_\otimes$ receives contributions from both the regions near $\alpha$ and its neighbours. This is particularly important for Rydberg excitations, where the excited electron density can extend far into regions occuped by neighbouring molecules, such that the resulting correction can be several eV.

We demonstrate the importance of the TFD correction in Figure~\ref{fig:tfd} for the structure function of anthracene, computed using the def2-TZVPD basis set containing diffuse orbitals, and otherwise the same settings as Figure~\ref{fig:structureFunctions}. In the left panel we turn the TFD correction off, which leads to significant structure below the lowest monomer excitation energy at $3.79\,\mathrm{eV}$, extending all the way down to $1.28\,\mathrm{eV}$. This is entirely absent in the right panel, where the TFD correction is switched on. The origin of this behaviour is in a small number of excited states: of the first 20 monomer excitations for anthracene, 7 are diffuse with energies $\Delta E_{\lambda} = \{5.91, 6.41, 6.48, 7.01, 7.06, 7.18, 7.26\}\,\mathrm{eV}$, and corresponding diagonal entries in the TFD energy matrix $D_\otimes^\mathrm{diag} = \{3.81,5.71,2.95,3.79,3.71,4.71,3.98\}\,\mathrm{eV}$. Of these, excited state $10$, for which $\Delta E_\lambda = 6.41\,\mathrm{eV}$ and $D_\otimes^{\mathrm{diag}} = 5.71\,\mathrm{eV}$ is particularly extreme, and is responsible for the structure near $1\,\mathrm{eV}$ when the TFD correction is omitted. By contrast, the largest diagonal entry for the compact states is $0.18\,\mathrm{eV}$. 

\begin{figure}[t]
    \centering
    \includegraphics[width=0.9\linewidth]{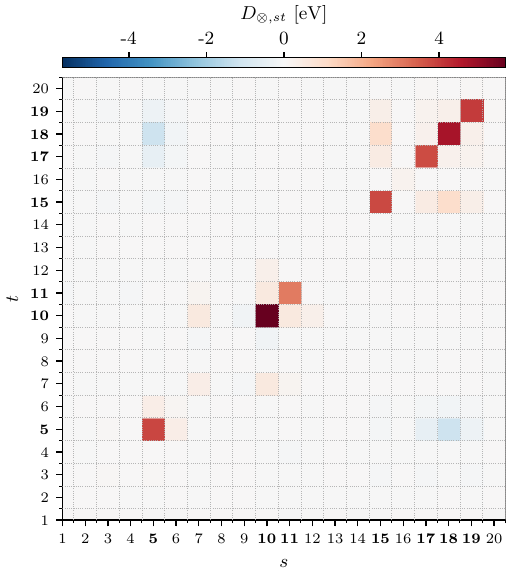}
    \caption{Thomas-Fermi-Dirac correction energy matrix, $D_\otimes$, for one of the anthracene molecules in the unit cell of its crystal. The diffuse states are highlighted in bold on each axis.}
    \label{fig:D_otimes}
\end{figure}

Beyond altering excitation energies, neglecting the TFD correction can also alter crystal state character, as large off-diagonal elements in $D_\otimes$ modify how the states mix. In Figure~\ref{fig:D_otimes}, we show $D_\otimes$ for one of the two anthracene molecules in the unit cell of its crystal. Aside from the large diagonal corrections to the diffuse states, we see that the $D_\otimes$ contains particularly large, $\mathcal{O}(\mathrm{eV})$, mixing terms between many of the diffuse states. Also notable is that diffuse states become more common amongst higher excitations, which is a general feature of higher energy bound electrons. For example in hydrogen, the characteristic orbital radius, $\langle r\rangle$, scales with the effective principal quantum number, $n^*$, as $(n^*)^2$. Consequently, when computing crystal structure for densely packed crystals, with diffuse basis sets, or with many exciton bands, the TFD correction should always be used with \texttt{SCarFFF}.

To validate the TFD correction, we also compared the band energies for a benzene molecule computed using \texttt{SCarFFF} to those of a benzene monomer and dimer computed using TD-DFT, both using the same settings as the anthracene crystal considered above. The dimer calculation naturally captures the effects of exchange and nonadditive kinetic energy between the two molecules, and splits the diffuse monomer state at $7.20\,\mathrm{eV}$ into two states at $7.12$ and $7.31\,\mathrm{eV}$. On the other hand, the Frenkel model neglecting the TFD correction for the same pair finds two bands at $5.33\,\mathrm{eV}$ and $5.38\,\mathrm{eV}$, almost $2\,\mathrm{eV}$ below where they should be. Including $D_\otimes$ shifts these back up to $7.24$ and $7.34\,\mathrm{eV}$, in excellent agreement with the dimer result, but at a fraction of the cost. We stress, however, that in general the TFD correction is not expected to exactly cancel the negative Coulomb shift for these states, as the nonadditive kinetic and exchange terms are genuine physical contributions. For example, in anthracene, the net change in the energy of the most heavily affected state, excited state 10, is approximately $ +0.6\,\mathrm{eV}$. Importantly, none of the exciton bands of any of the molecules considered in this work collapse to anomalously low energies once the TFD correction is applied.

\section{Ewald Split}
\label{app:Ewald}
In this appendix we discuss the computation of the short and long range Ewald terms in~\texttt{SCarFFF}. In each case, we will focus on the derivation of the $J$ terms, and extend the results to $D$. 

\subsection{Short Range Term}
\label{app:shortRange}
Beginning with the expression for the short range interaction,~\eqref{eq:JSRMain}, we first apply~\eqref{eq:angularCoefficients} to expand the integral in terms of spherical harmonics, yielding
\begin{align}
    \mathcal{J}^{\mathrm{SR}}_{\lambda_i\lambda_j'}(\vec{k})&=\frac{\alpha_\mathrm{EM}}{2\pi^2}\sum_{\Delta\vec{R}}\sum_{\ell,\ell'}\sum_{m,m'}(1-\delta_{\alpha\beta}) e^{i\vec{k}\cdot \Delta\vec{R}} \notag \\
    &\times \int dq\, \left[1-e^{-\frac{q^2}{4\kappa^2}}\right] f_{\lambda_i,\ell m}(q) f^*_{\lambda_j',\ell'm'}(q)\notag \\
    &\times \int d^2\Omega_q\, Y_{\ell}^m(\hat q) Y_{\ell'}^{m'*}(\hat q)e^{i\vec{q}\cdot \vec{d}_{\alpha\beta}},
\end{align}
with $\vec{d}_{\alpha\beta} = \bm\tau_i - \bm\tau_j-\Delta\vec{R}$ the separation vector between the two molecules. 

We now focus on the angular integral, which we denote $\mathcal{I}_\Omega$, and notice that the Jacobian for any choice of rotation $\hat q \to \hat q_{\alpha\beta}\equiv \mathcal{S}_{\alpha\beta}\hat q$ is unity, with $\mathcal{S}_{\alpha\beta} \in SO(3)$. As we will see, an appropriate choice of rotation for each $(\alpha,\beta)$ pair will simplify our final result significantly. Consequently, $\mathcal{I}_\Omega$ can be rewritten as
\begin{equation}
    \mathcal{I}_\Omega(\mathcal{S}_{\alpha\beta}) = \int d^2\Omega_{q} Y_{\ell}^m(\hat q_{\alpha\beta}) Y_{\ell'}^{m'*}(\hat q_{\alpha\beta})e^{i\vec{q_{\alpha\beta}}\cdot \vec{d}_{\alpha\beta}}.
\end{equation}
After moving the rotation matrix onto the separation vector, using $(\mathcal{R}\vec{a})\cdot \vec{b} = \vec{a} \cdot (\mathcal{R}^{-1}\vec{b})$, we perform the plane-wave expansion
\begin{equation}
    e^{i\vec{q}\cdot \vec{d}'_{\alpha\beta}} = 4\pi\sum_{L,M} i^{L} j_L(qd_{\alpha\beta}) Y_{L}^M(\hat q) Y_L^{M*}(\hat d'_{\alpha\beta}),
\end{equation}
with $\vec{d}'_{\alpha\beta} = \mathcal{S}_{\alpha\beta}^{-1} \vec{d}_{\alpha\beta}$, and $j_L$ a spherical Bessel function. It may already be clear that choosing $\mathcal{S}_{\alpha\beta}$ such that $\hat d_{\alpha\beta}' = \hat z$ will simplify the plane wave expansion, and subsequently the final result significantly. However, to fully illustrate the power of this choice, we continue with arbitrary $\mathcal{S}_{\alpha\beta}$ for now. 

Once again making use of~\eqref{eq:complexHarmonicRotation}, we perform the integral over three spherical harmonics appearing in $\mathcal{I}_\Omega$
\begin{align}
    I_Y &= \int d^2\Omega_q \,Y^{m}_{\ell}(\hat q_{\alpha\beta}) Y^{m'*}_{\ell'}(\hat q_{\alpha\beta}) Y_{L}^M(\hat q) \notag \\
    &= \sum_{\mu,\mu'} \mathrm{D}_{\mu m}^{(\ell)}(\mathcal{S}^{-1}_{\alpha\beta}) \mathrm{D}_{\mu' m'}^{(\ell')*}(\mathcal{S}^{-1}_{\alpha\beta}) \mathcal{G}_{\ell \mu,LM}^{\ell'\mu'},
\end{align}
with $\mathcal{G}_{\ell \mu,LM}^{\ell'\mu'}$ a Gaunt coefficient, defined by
\begin{align}
    \mathcal{G}_{\ell \mu,LM}^{\ell'\mu'} &=  (-1)^{\mu'} \sqrt{\frac{(2\ell+1)(2L+1)(2\ell'+1)}{4\pi}} \notag \\
    & \times \threej{\ell}{L}{\ell'}{\mu}{M}{-\mu'} \threej{\ell}{L}{\ell'}{0}{0}{0},
\end{align}
where the large bracketed objects are Wigner-$3j$ symbols, the first of which is only non-zero for $\mu + M - \mu' = 0$. Collecting everything, we arrive at the final result for an arbitrary rotation
\begin{align}
    \mathcal{J}^{\mathrm{SR}}_{\lambda_i\lambda_j'}(\vec{k})&=\frac{2\alpha_\mathrm{EM}}{\pi}\sum_{\Delta\vec{R}}\sum_{\ell,\ell'}\sum_{\mu,\mu'}(1-\delta_{\alpha\beta}) e^{i\vec{k}\cdot \Delta\vec{R}} \notag \\
    &\hspace{-1.5cm}\times \int dq\, \left[1-e^{-\frac{q^2}{4\kappa^2}}\right] \bar f^{\alpha\beta}_{\lambda_i,\ell \mu}(q) \mathcal{P}^{\alpha\beta}_{\ell \mu,\ell'\mu'}(q) \bar f^{\alpha\beta*}_{\lambda_j',\ell'\mu'}(q),
\end{align}
where we have defined the pair-frame rotated coefficients
\begin{align}\label{eq:pairFrameCoefficients}
    \bar f^{\alpha\beta}_{\lambda_i,\ell \mu}(q) &= \sum_{m} \mathrm{D}^{(\ell)}_{\mu m}(\mathcal{S}_{\alpha\beta}^{-1}) f_{\lambda_i,\ell m}(q) \notag \\
    &= |\mathcal{R}_i|^{\ell}\sum_{m'} \mathrm{D}_{\mu m'}^{(\ell)}(\mathcal{S}_{\alpha\beta}^{-1}\widetilde{\mathcal{R}}_i) f_{\lambda,\ell m'}(q),
\end{align}
and the plane-wave factor
\begin{equation}
    \mathcal{P}^{\alpha\beta}_{\ell\mu,\ell'\mu'}(q) = \sum_{L} i^L Y_{L}^{M*}(\hat d'_{\alpha\beta}) j_L(q d_{\alpha\beta})\mathcal{G}_{\ell\mu,LM}^{\ell'\mu'},
\end{equation}
with $M = \mu' - \mu$ fixed by the symmetries of the Gaunt coefficient. For the trivial rotation, $\mathcal{S}_{\alpha\beta} = \mathbb{I}$, evaluating the contribution to $\mathcal{J}^{\mathrm{SR}}$ at each lattice separation vector requires the evaluation of five nested sums, each with an integral containing several special functions. At large $\ell_\mathrm{max}$ this becomes particularly cumbersome, in particular due to the large number of Gaunt coefficients and spherical harmonics that must be evaluated. Specialising to the pair-frame rotation, which sets $\hat d'_{\alpha\beta} = \hat z$, the spherical harmonics collapse to
\begin{equation}
    Y_{L}^{M*}(\hat d'_{\alpha\beta}=\hat z) = \sqrt{\frac{2L+1}{4\pi}} \delta_{M0}.
\end{equation}
This leads us to the pair-frame plane-wave factor
    \begin{equation}
    \bar{\mathcal{P}}^{\alpha\beta}_{\ell\ell',\mu}(q) = \sum_{L} i^L \sqrt{\frac{2L+1}{4\pi}} j_L(q d_{\alpha\beta})\mathcal{G}_{\ell\mu,L0}^{\ell'\mu},
\end{equation}
which, thanks to the Gaunt coefficients now enforcing $\mu = \mu'$ gives the far simpler expression for the short-range contribution
\begin{align}\label{eq:JSRFinal}
    \mathcal{J}^{\mathrm{SR}}_{\lambda_i\lambda_j'}(\vec{k})&=\frac{2\alpha_\mathrm{EM}}{\pi}\sum_{\Delta\vec{R}}\sum_{\ell,\ell'}\sum_{\mu}(1-\delta_{\alpha\beta}) e^{i\vec{k}\cdot \Delta\vec{R}} \notag \\
    &\hspace{-1.5cm}\times \int dq\, \left[1-e^{-\frac{q^2}{4\kappa^2}}\right] \bar f^{\alpha\beta}_{\lambda_i,\ell \mu}(q) \bar{\mathcal{P}}^{\alpha\beta}_{\ell\ell',\mu}(q) \bar f^{\alpha\beta*}_{\lambda_j',\ell'\mu}(q),
\end{align}
with one fewer angular momentum sum than the naive result, and no explicit spherical harmonic evaluations. As an added benefit, the number of non-zero Gaunt coefficients to be computed scales asymptotically as $\ell_\mathrm{max}^4$, as opposed to $\ell_\mathrm{max}^5$. The trade-off is that we instead need to compute an additional rotation matrix, and consequently a set of Wigner-$D$ matrices at each molecular site in the crystal $\alpha = (\Delta \vec{R},A_i)$, as opposed to at each site in the unit cell, $A_i$. Fortunately, due to the Ewald split, the total number of molecular sites that we need to include should not be orders of magnitude larger than the number of sites in the unit cell, and so the pair-frame rotation significantly reduces the cost of computing $\mathcal{J}^{\mathrm{SR}}$.

The result for the $D$ term,~\eqref{eq:rawD}, follows immediately from rewriting the site sum as
\begin{equation}
    \sum_{\gamma\neq \alpha} = \sum_{C_k} \sum_{\Delta\vec{R}} (1-\delta_{\alpha\gamma}),
\end{equation}
with $C_k$ the $k^\mathrm{th}$ image of molecule species $C$ in the unit cell. The result is
\begin{align}
    \mathcal{D}^{\mathrm{SR}}_{\lambda_i\lambda_j'}&=\frac{2\alpha_\mathrm{EM}}{\pi}\delta_{A_i B_j}\sum_{C_k}\sum_{\Delta\vec{R}}\sum_{\ell,\ell'}\sum_{\mu}(1-\delta_{\alpha\gamma}) \notag \\
    &\hspace{-1.5cm}\times \int dq\, \left[1-e^{-\frac{q^2}{4\kappa^2}}\right] \bar \Delta^{\alpha\gamma}_{A_i,st;\ell \mu}(q) \bar{\mathcal{P}}^{\alpha\gamma}_{\ell\ell',\mu}(q) \bar \Xi^{\alpha\gamma*}_{C_k,\ell'\mu}(q),
\end{align}
where $\bar \Delta$ and $\bar \Xi$ are the pair-frame rotated coefficients, defined analogously to~\eqref{eq:pairFrameCoefficients} for the difference and net charge density form factors
\begin{align}
    \Delta_{A_i,st}(\vec{q}) &= \int d^3r \, e^{i\vec{q}\cdot \vec{r}}\left[\Phi_{A_i}^{t\to s}(\vec{r}) - \delta_{st} n_{A_i}(\vec{r})\right], \\
    \Xi_{C_k}(\vec{q}) &= \int d^3r \, e^{i\vec{q}\cdot \vec r} \xi_{C_k}(\vec{r}),
\end{align}
which are themselves related to reference form factors through relations analogous to~\eqref{eq:rotatedAngularCoefficients} and~\eqref{eq:angularCoefficients}. 

Note that as we only compute the form factors up to some $q = q_\mathrm{max}$, the short range Ewald integrals carry some inherent truncation error if only the gridpoints used in the structure function computation are used. Fortunately, we can estimate this uncertainty cheaply using a Gaussian envelope function and extend the grid accordingly when computing these integrals. If necessary, the grid spacing is also refined in order to resolve the fastest oscillating Bessel function in the integrand, which typically requires $\Delta q \sim 2\pi/R_\mathrm{max}$. 

\subsection{Long Range Term}
\label{app:longRange}
The result for the long range term proceeds somewhat differently. Starting from the long range analogue of~\eqref{eq:JSRMain}, we first split the partial lattice sum into its complete and self components
\begin{equation}
    \sum_{\Delta\vec{R}}(1-\delta_{\alpha\beta})(\dots) = \sum_{\Delta\vec{R}}(\dots) - (\dots)\Big|_{\Delta\vec{R}=0, A_i = B_j},
\end{equation}
such that $\mathcal{J}^{\mathrm{LR}}$ splits into $\bar{\mathcal{J}}^{\mathrm{LR}} - \mathcal{J}^{\mathrm{self}}$, with the latter term the self-interaction terms that must be subtracted later. Splitting the lattice sum as above allows us to use Poisson summation on the first term, which as per~\eqref{eq:poissonSummation} yields
\begin{equation}
    \bar{\mathcal{J}}^{\mathrm{LR}}_{\lambda_i \lambda_j'}(\vec{k}) = \frac{4\pi \alpha_\mathrm{EM}}{V_\mathrm{cell}} \sum_\vec{\vec{Q}} \frac{1}{Q^2} e^{-\frac{Q^2}{4\kappa^2}} f_{\lambda_i}(\vec{Q}) f^*_{\lambda_j'}(\vec{Q}),
\end{equation}
with $\vec{Q} = \vec{k} + \vec{G}$, such that the sum is effectively just one over reciprocal lattice vectors at fixed $\vec{k}$. Much like the real space lattice sum in the short range term, the reciprocal lattice sum must be truncated at some $G_\mathrm{max}$. Fortunately, as a consequence of the Ewald split, the sum converges rapidly and so $G_\mathrm{max}$ can be set to just a few lattice vectors. Note also that, as discussed in Appendix~\ref{app:stars}, the $\vec{q}$ grid is not necessarily closed under reciprocal lattice translations. As such, whilst each $\vec{q}$ must correspond to one $\vec{Q} = \vec{k} + \vec{G}$ at crystal momentum $\vec{k}$, the remaining $\vec{Q}' = \vec{k} + \vec{G'} \neq \vec{Q}$ need not lie on the sampled grid. We therefore evaluate the form factor at $\vec{Q}'$ using interpolation with cubic Hermite splines.

We must now take care with the $\vec{Q} = \vec{0}$ term. The form factors vanish at the reciprocal space origin, but the $1/Q^2$ term complicates things. As such, we expand the form factors near the origin and take the limit as $Q \to 0^+$ to find
\begin{equation}
    \lim_{Q \to 0^+} \frac{f_{\lambda_i}(\vec{Q}) f_{\lambda_j'}^*(\vec{Q})}{Q^2} = (\hat Q \cdot \bm\mu_{\lambda_i})(\hat Q\cdot \bm\mu_{\lambda'_j}^*),
\end{equation}
with $\bm \mu_{\lambda_i}$ the transition dipole moment of excitation $\lambda_i = (A_i,s)$. However, the limit depends on the direction of $\hat Q$, and the value to be used is fixed by the boundary condition at the surface of the sample. Two common choices are those of a spherical sample in vacuum, for which we average over directions, and the conducting or ``tin foil'' boundary condition, for which we set the boundary term to zero. The most general result is~\cite{deLeeuw:1980}
\begin{equation}
     \frac{f_{\lambda_i}(\vec{Q}) f_{\lambda_j'}^*(\vec{Q})}{Q^2}\Bigg|_{\vec{Q} = 0} = \frac{\bm \mu_{\lambda_i} \cdot \bm \mu_{\lambda'_j}^*}{2 \epsilon_b + 1},
\end{equation}
with $\epsilon_b$ the relative permittivity of the medium surrounding the sample. The choices $\epsilon_b = 1$ and $\epsilon_b \to \infty$ correspond to the aforementioned spherical vacuum and conducting boundary conditions, respectively. The long range $J$ term, including the unphysical contribution from the self-interaction term, therefore reads
\begin{align}\label{eq:JLRPlusSelf}
    \bar{\mathcal{J}}^{\mathrm{LR}}_{\lambda_i \lambda_j'}(\vec{k}) &= \frac{4\pi \alpha_\mathrm{EM}}{V_\mathrm{cell}} \Bigg[\frac{\bm \mu_{\lambda_i} \cdot \bm \mu_{\lambda'_j}^*}{2 \epsilon_b + 1} \delta_{\vec{k},\vec{0}}\notag \\ &+\sum_\vec{\vec{Q} \neq \vec{0}} \frac{1}{Q^2} e^{-\frac{Q^2}{4\kappa^2}} f_{\lambda_i}(\vec{Q}) f^*_{\lambda_j'}(\vec{Q})\Bigg].
\end{align}
The dipoles themselves follow neatly in the spherical basis from the low-$q$ expansion of the reference angular coefficients
\begin{equation}
    \mu_{\lambda,-m} \simeq -i \sqrt{\frac{3}{4\pi}}(-1)^{m}\lim_{q \to 0} \left(\frac{f_{\lambda,1m}(q)}{q}\right),
\end{equation}
and are related to their rotated analogues by $\bm \mu_{\lambda_i} = \mathcal{R}_i \bm \mu_{\lambda}$. The required scalar product follows from $\vec{a} \cdot \vec{b}^* = \sum_m a_m b_m^*$. In \texttt{SCarFFF}, we obtain the limit by explicitly evaluating the form factor coefficients $f_{\lambda,1m}$ at very small $q$, by default $q_\mathrm{bc} = 0.1\,\mathrm{eV}$, below which we see machine-precision agreement with the dipole moments derived from TD-DFT. However, we note that this is a configurable parameter in the code, and can be changed as necessary.

For completeness, the self-term that must also be explicitly subtracted is given by
\begin{align}\label{eq:JLRSelf}
    \mathcal{J}^{\mathrm{self}}_{\lambda_i\lambda_j'}&=\frac{\alpha_\mathrm{EM}}{2\pi^2}\delta_{A_iB_j}\sum_{\ell,\mu} \int dq\, e^{-\frac{q^2}{4\kappa^2}} f_{\lambda,\ell \mu}(q) f^*_{\lambda',\ell\mu}(q),
\end{align}
which follows from replacing the short range Ewald kernel in~\eqref{eq:JSRFinal} and taking the limit $d_{\alpha\beta} \to 0$.

The $D$ terms follow by analogy with~\eqref{eq:JLRPlusSelf} and~\eqref{eq:JLRSelf}
\begin{align}
    \mathcal{D}^{\mathrm{self}}_{\lambda_i \lambda_j'} &= \frac{\alpha_\mathrm{EM}}{2\pi^2} \delta_{A_i B_j}\sum_{\ell,\mu} \int dq\,e^{-\frac{q^2}{4\kappa^2}} \Delta_{A_i,st;\ell \mu}(q) \Xi_{A_i,\ell\mu}^*(q), \\
    \bar{\mathcal{D}}^{\mathrm{LR}}_{\lambda_i \lambda_j'} &= \frac{4\pi \alpha_\mathrm{EM}}{V_\mathrm{cell}} \delta_{A_i B_j}\sum_{C_k}\Bigg[\frac{\bm d_{A_i,st} \cdot \bm \chi_{C_k}^*}{2 \epsilon_b + 1} \notag \\ &+\sum_\vec{\vec{G} \neq \vec{0}} \frac{1}{G^2} e^{-\frac{G^2}{4\kappa^2}} \Delta_{A_i,st}(\vec{G}) \Xi^*_{C_k}(\vec{G})\Bigg],
\end{align}
with $\vec{d}$ and $\bm{\chi}$ the dipoles corresponding to the $\Delta$ and $\Xi$ form factors, respectively.

\subsection{Ewald Parameter}
\label{app:ewaldParameter}
We now discuss how the Ewald parameter, $\kappa$, alongside the two cutoffs, $R_\mathrm{max}$ and $G_\mathrm{max}$, are chosen within \texttt{SCarFFF}. The role of $\kappa$ is to split the lattice sum between the short and long range terms so as to minimise truncation error. As neither term should dominate the error budget, we first constrain the estimated truncation error from each sum, which we know should decay roughly as
\begin{equation}
    \delta_R \simeq A_R\,e^{-\kappa^2(R_\mathrm{max}-R_0)^2}, \qquad \delta_G \simeq A_G\,e^{-\frac{G_\mathrm{max}^2}{4\kappa_\mathrm{eff}^2}},
\end{equation}
to be equal to one another. Here $R_0 = k_R (V_\mathrm{cell}/Z_\mathrm{mol})^{\frac{1}{3}}$, with $Z_\mathrm{mol}$ the number of molecules in the unit cell, such that the bracketed quantity tracks the average volume per molecule, accounts for the fact that elements of charge density can be closer than the molecular centres. The reciprocal space factor, $\kappa_\mathrm{eff}$, satisfies $\kappa_\mathrm{eff}^{-2} = \kappa^{-2} + \sigma_\mathrm{0}^{-2}$, and accounts for long range term decay due to both the Ewald split, along with the natural form factor decay. All remaining parameters, $A_G$, $A_R$, $k_R$, and $\sigma_\mathrm{0}$ are found empirically. We give their values in Table~\ref{tab:ewaldFits}, which we differentiate for $D$ and $J$, as both converge at different rates. Consequently, we use different Ewald splits for the two terms in order to minimise computational const.
\begin{table}[t]
\renewcommand{\arraystretch}{1.5}
\renewcommand{\tabcolsep}{8pt}
\centering
\begin{tabular}{c|c|c}
                                & $D$                  & $J$             \\ \hline\hline
$A_R$                           & 2                    & 0.01            \\ \hline
$A_G$                           & 15                   & 0.4             \\ \hline
$\sigma_0\,[\mathrm{\AA}^{-1}]$ & $\infty$             & 2.5             \\ \hline
$k_R$                           & \multicolumn{2}{c}{1.5}             \\ \hline
$B_R$             & $0.33$               & $1$         \\ \hline
$B_G$             & $8.5\cdot 10^{-3}$              & $7.9$           \\ \hline
$\{B_{F,1}, B_{F,2}\}$ & \multicolumn{2}{c}{$\{22,40\}$} \\ \hline
$\{\alpha_1, \alpha_2\}$        & $\{0,\frac{10}{3}\}$ & $\{1,3\}$       \\ \hline
$\{\beta_1,\dots,\beta_5\}$     & $\{2,0,1,1,-1\}$     & $\{1,1,0,0,1\}$
\end{tabular}
\caption{Fitted constants in our truncation error and cost models, which we keep separate for the $D$ and $J$ contributions to the Hamiltonian matrix. We naturally expect $\sigma_0 \to \infty$ for the $D$ matrix terms, as the nuclear form factor, which is a sum of point charge contributions, does not decay exponentially in momentum space. The above values for the $B$ coefficients are normalised to $B_R^J = 1$.}\label{tab:ewaldFits}
\end{table}
Equating the errors from each sum yields our first expression relating the three free parameters
\begin{align}
    \kappa^2 &= \frac{-b_\kappa + \sqrt{b_\kappa^2 - 4a_\kappa c_\kappa}}{2a_\kappa}, \\
    a_\kappa &= (R_\mathrm{max}-R_0)^2, \\
    b_\kappa &= \ln\left(\frac{A_G}{A_R}\right)-\frac{G_\mathrm{max}^2}{4\sigma_0^2}, \\
    c_\kappa &= -\frac{G_\mathrm{max}^2}{4}.
\end{align}
This leaves the freedom to choose both $G_\mathrm{max}$ and $R_\mathrm{max}$. With $\delta_R = \delta_G = \delta$, one of these can be rewritten in terms of the desired truncation error, $\delta_\mathrm{tot} =\sqrt{2}\delta$, which can be tuned to trade truncation error for computation time. We choose to peg $R_\mathrm{max}$ to $\delta_\mathrm{tot}$, yielding
\begin{align}
    R_\mathrm{max} &= R_0+\sqrt{L_R\left(\frac{4L_G}{G_\mathrm{max}^2}-\frac{1}{\sigma_0^2}\right)}, \\
    L_{R/G} &= \ln\left(\frac{\sqrt{2}A_{R/G}}{\delta_\mathrm{tot}}\right).
\end{align}
This leaves us with just one degree of freedom, $G_\mathrm{max}$. Setting \textit{e.g.} $G_\mathrm{max} = 0$ here would, by construction, achieve the desired truncation error, but would require $R_\mathrm{max} \to \infty$, effectively undoing the Ewald split. Our last constraint should therefore be that which minimises the total amount of computational work
\begin{equation}
    W = c_R \left(\frac{4\pi R_\mathrm{max}^3}{3V_\mathrm{cell}}\right) + c_G \left(\frac{V_\mathrm{cell} G_\mathrm{max}^3}{6\pi^2}\right) + c_F,
\end{equation}
where the $c_R$, $c_G$, and $c_F$ are, in turn, the ``cost'' per real space and reciprocal lattice term evaluation, and for the form factor evaluations, which may depend on their respective cutoffs, and the bracketed expressions are estimates for the number of terms up to $R_\mathrm{max}$ and $G_\mathrm{max}$, respectively. Substituting in our expression for $R_\mathrm{max}$, and minimising with respect to $G_\mathrm{max}$ yields 
the $G_\mathrm{max}$ that minimises work with the desired truncation error. Aside from $R_\mathrm{max}$ and $G_\mathrm{max}$, the cost coefficients depend on the number of radial grid points, $n_q$, the maximum momentum transfer and angular momentum, $q_\mathrm{max}$ and $\ell_\mathrm{max}$, respectively, the number of monomer transitions considered, $n_\mathrm{tr}$, the number of molecules in the unit cell, $Z_\mathrm{mol}$, the number of symmetry stars, $n_*$, and finally the number of primitive pair terms in the form factor construction, $n_\mathrm{pair}$, through the power laws
\begin{align}
    c_R &= B_R \,\left[\frac{Z_\mathrm{mol}}{4}\right]^2 \left[\frac{n_\mathrm{tr}}{12}\right]^{\alpha_1} \left[\frac{\ell_\mathrm{max}}{24}\right]^{\alpha_2} \left[\frac{R_\mathrm{max}}{15\,\mathrm{\AA}}\right]^{\frac{1}{2}}, \\
    c_G &= B_G \,\left[\frac{n_\mathrm{tr}}{12}\right]^{\beta_1} \left[\frac{n_q}{250}\right] \left[\frac{n_*}{2500}\right]^{\beta_2} \left[\frac{20\,\mathrm{keV}}{q_\mathrm{max}}\right]^{\beta_3} \notag \\ 
    &\times \left[\frac{500\,\mathrm{\AA}^{3}}{V_\mathrm{cell}}\right]^{\beta_4}\left[\frac{G_\mathrm{max}}{2.5\,\mathrm{keV}}\right]^{\beta_5}, \\
    c_F &= \left(B_{F,1} + B_{F,2}\left[\frac{n_\mathrm{tr}}{12}\right]^2\right)\left[\frac{n_\mathrm{pair}}{15000}\right]\left[\frac{\ell_\mathrm{max}}{24}\right]^2 \notag \\
    &\times \left[\frac{R_\mathrm{max}}{15\,\mathrm{\AA}}\right]^{\frac{1}{2}},
\end{align}
where the constants $B_i$, $\alpha_i$, and $\beta_i$ are given in Table~\ref{tab:ewaldFits}. For $D$, the values $\beta_4 = 1$ and $\beta_5 = -1$ suggest that the total work does not depend on the number of terms in a reciprocal space volume $\sim G_\mathrm{max}^{3}$; rather, the reciprocal space work for $D$ is dominated by the initial construction of the form factors and interpolants. As the minimum work condition is a particularly complex function of $G_\mathrm{max}$, we solve it numerically at runtime.

\section{Symmetry Reduction}
\label{app:stars}

In this appendix we detail the relations between the eigenvalues and eigenvectors of the Hamiltonian, $H_{\lambda_i\lambda'_j}(\vec{k})$, at symmetry-equivalent crystal momenta.

We first exploit time-reversal symmetry. As we choose to work with real atomic orbitals, it follows that both the $D$ and $J$ terms of the Hamiltonian are real. The Hamiltonian therefore satisfies
\begin{equation}
    H_{\lambda_i \lambda_j'}(-\vec{k}) = H_{\lambda_i\lambda_j'}^*(\vec{k}),
\end{equation}
whilst its eigenvalues and eigenvectors at crystal momentum $\vec{k}$, and its inversion partner $-\vec{k}$, are related by
\begin{equation}\label{eq:timeReversal}
    \Delta E_n(-\vec{k}) = \Delta E_{n}(\vec{k}), \quad C_{\lambda_i}^{(n)}(\vec{-k}) = C_{\lambda_i}^{(n)*}(\vec{k}).
\end{equation}
This roughly halves the number of diagonalisations required.

Next, we use the space group symmetries of the crystal. Here the relations between the eigensystems at symmetry-equivalent $\vec{k}$ points are more complex, but offer more substantial reductions than time-reversal alone. To maximise the symmetry reduction, we require the full set of space group operations, which we continue to label $\Lambda_i$, but now with $i$ running over all operations rather than just those generating a unique symmetry image. The reason for this is that two operations mapping the reference to the same image can still have different effects on $\vec{k}$.

Under the action of a space group element, $\Lambda_i$, a molecule located at position $\vec{r}_j$ in the crystal is mapped to
\begin{equation}
    \Lambda_i\vec{r}_j = \mathcal{R}_{i}\vec{r}_j + \bm{\tau}_i,
\end{equation}
with $\mathcal{R}_i \in O(3)$ and $\bm\tau_i$ the rotation and translations associated with $\Lambda_i$, respectively. However, in order for $\Lambda_i$ to represent a valid symmetry of the crystal, the original molecule must be mapped onto an equivalent molecule in the unit cell, modulo a lattice vector. It follows that
\begin{equation}
    \Lambda_i\vec{r}_j = \vec{r}_{j'} + \vec{L}_{ij},
\end{equation}
with $A_{j'}=\Lambda_i(A_j)$ the equivalent molecule in the same cell as $j$, and $\vec{L}_{ij}$ the lattice vector from the representative to the actual copy that $j$ is mapped onto by $\Lambda_i$. The corresponding unitary operator, $\hat U_{\Lambda_i}(\vec{0})$, therefore acts on Frenkel states according to
\begin{equation}\label{eq:groupFrenkelAction}
    \hat{U}_{\Lambda_i}(\vec{0}) \ket{\vec{R},A_j,s} = \sum_{s'} \zeta^{(s,s')}_{A,ij}\ket{\vec{R}',A_{j'},s'}, 
\end{equation}
with $\vec{R}'=\mathcal{R}_i\vec{R}+\vec{L}_{ij}$, and $\zeta^{(s,s')}_{A,ij}$ a site symmetry matrix, which we discuss at length in Appendix~\ref{app:symmMatrix}. Consequently, the Bloch states transform as
\begin{widetext}
    \begin{align}
        \hat U_{\Lambda_i}(\vec{0}) \ket{\Psi_n(\vec{k})} &= N_\mathrm{cell}^{-\frac{1}{2}} \sum_{\vec{R},A_j,s} e^{i\vec{k} \cdot \vec{R}} C_{(A_j,s)}^{(n)}(\vec{k}) \sum_{s'} \zeta^{(s,s')}_{A,ij}\ket{\vec{R}',A_{j'},s'} \notag \\
        &= N_\mathrm{cell}^{-\frac{1}{2}} \sum_{\vec{R}',A_j,s'} e^{i\vec{k}_i \cdot \vec{R}'}\left[e^{-i\vec{k}_i\cdot \vec{L}_{ij}}\sum_{s} \zeta_{A,ij}^{(s,s')}C_{(A_j,s)}^{(n)}(\vec{k})\right] \ket{\vec{R}',,A_{j'},s'},
    \end{align}
\end{widetext}
which is itself a Bloch state, $\ket{\Psi_n(\vec{k}_i)}$, at the transformed momentum $\vec{k}_i = \mathcal{R}_i \vec{k}$, with exciton band energy $\Delta E_{n}(\vec{k}_i)$ and mixing coefficients
\begin{equation}\label{eq:starVectors}
    C_{(A_{j'},s')}^{(n)}(\vec{k}_i) = e^{-i\vec{k}_i\cdot \vec{L}_{ij}}\sum_{s} \zeta_{A,ij}^{(s,s')}C_{(A_j,s)}^{(n)}(\vec{k}).
\end{equation}
Finally, since the space group operations are a symmetry of the Hamiltonian, it follows that
\begin{align}
    \hat H_{\mathrm{crys}}'\ket{\Psi_n(\vec{k}_i)} &= \hat{U}_{\Lambda_i}(\vec{0})\hat H_{\mathrm{crys}}'\ket{\Psi_n(\vec{k})} \notag \\
    &= \Delta E_n(\vec{k})\ket{\Psi_n(\vec{k}_i)}, \\
    \implies \Delta E_{n}(\vec{k}_i) &= \Delta E_n(\vec{k}), \label{eq:starValues}
\end{align}
where $\hat H'_\mathrm{crys} = \hat H_\mathrm{crys} - E_G$. As a consequence, once we know the eigenvalues and eigenvectors at some crystal momentum $\vec{k}$, we can use the relations~\eqref{eq:starVectors} and~\eqref{eq:starValues} to find the solutions to the eigensystems at all momenta $\vec{k}_i = \mathcal{R}_i\vec{k}$, without the need to repeat the expensive diagonalisation step. This set of points, $\vec{k}_i$, is collectively known as the \textit{star} of $\vec{k}$, and allows us to reduce the number of diagonalisations by approximately the order of the crystal point group. The exception is for centrosymmetric point groups, where any operations that include inversion are already accounted for by the time-reversal symmetry of the Hamiltonian,~\eqref{eq:timeReversal}. 

Notice, however, that points on an arbitrary momentum grid need not map onto itself under point group operations. For example, an $n$-fold rotation symmetry about the $z$-axis will only map a uniformly spaced set of points onto itself if their spacing in $\phi_q$, the azimuth angle, is $2\pi/(mn)$, with $m \in \mathbb{N}$, or equivalently if there are $mn$ total points on $\phi \in [0,2\pi)$. Symmetry operations which mix axes, \textit{e.g.} a fourfold rotation about the $x$-axis, have more complicated requirements for a grid to map onto itself. As such, to maximise the number of operations that can be used by the star relations, whilst minimising the complexity of momentum grid construction, we restrict our symmetry reduction to the operations that preserve the polar axis, $\mathcal{R}_i \hat z = \pm \hat z$, and adjust the number of $\phi_q$ points to maximise the number of these operations that are compatible with the grid. In practice, this amounts to extending the number of $\phi_q$ to at most a multiple of $12$, which allows for any combination of one, two, three, four, and sixfold rotations, with sixfold rotations the maximum found in any crystallographic point group.

One final symmetry worth mentioning is that under reciprocal lattice translations,
\begin{equation}
    H_{\lambda_i \lambda_j'}(\vec{k} + \vec{G}) = H_{\lambda_i \lambda_j'}(\vec{k}),
\end{equation} 
which relates the eigensystems at momentum transfer points separated by a reciprocal lattice vector, $\vec{q}$ and $\vec{q} + \vec{G}$. With an appropriate grid, this could further reduce the number of diagonalisations by connecting points with different $q = |\vec{q}|$. However, as these translations modify both the modulus and direction of the momentum transfer, they are significantly more difficult to accommodate with a spherical grid. As a result, we do not exploit this additional reduction here.

\subsection{Site Symmetry Matrix}
\label{app:symmMatrix}

Here we demonstrate that acting with a symmetry group operation on an image state can introduce an additional mixing between states, and derive its form. Starting from~\eqref{eq:groupFrenkelAction}, and rewriting the image state in terms of its reference state, as given in~\eqref{eq:unitaryOperator}, we find
\begin{equation}
    \hat U_{\Lambda_i}(\vec{0}) \ket{\vec{R},A_j,s} = \hat U_{\Lambda_i}(\vec{0}) \hat U_{\Lambda_j}(\vec{R})\ket{A,s}.
\end{equation}
As discussed in Section~\ref{app:stars}, this composite operation must carry $A$ onto the image $A_{j'}$ in the cell at $\vec{R}' = \mathcal{R}_i \vec{R}+\vec{L}_{ij}$, and so the same image can be reached by application of the operator $\hat U_{\Lambda_{j'}}(\vec{R}')$. Consider, however, a scenario in which the molecule in question is centrosymmetric. The composite operator may first invert and translate the molecule, followed by a pure translation, whilst the single operator path to the image molecule is solely a translation. In this case, the molecule will arrive inverted from the first path, and upright from the second. Owing to its inversion symmetry, however, the outcomes of the two routes are indistinguishable as far as nuclei are concerned. More generally, the two routes may differ by any operation, $h_{ij}$, that leaves the reference molecule unchanged, such that
\begin{equation}
    \Lambda_{i}(\vec{0}) \Lambda_j(\vec{R}) = \Lambda_{j'}(\vec{R}') h_{ij}.
\end{equation}
Acting with both sets of operations on an arbitrary position vector $\vec{r}$ and matching terms, one finds the rotation and translation associated with $h_{ij}$
\begin{align}
    \mathcal{R}_{h_{ij}} &= \mathcal{R}_{j'}^{-1} \mathcal{R}_i \mathcal{R}_j, \\
    \bm \tau_{h_{ij}} &= \mathcal{R}_{j'}^{-1}(\mathcal{R}_i \bm{\tau}_j + \bm\tau_i - \bm\tau_{j'} - \vec{L}_{ij}).
\end{align}
The key point, however, is that whilst $h_{ij}$ maps every nucleus onto an equivalent site, it need not leave the electronic state unchanged. That is to say that, in general, $\hat U_{h_{ij}} \ket{A,s} \neq \ket{A,s}$, where $\hat U_{h_{ij}}$ denotes the unitary operator associated with the operation $h_{ij}$. The new state must however belong to the same molecule, such that by inserting a complete set of states we find
\begin{align}
    \hat U_{h_{ij}}\ket{A,s} &= \sum_{s'} \zeta_{A,ij}^{(s,s')} 
    \ket{A,s'}, \\
    \zeta_{A,ij}^{(s,s')} &= \braket{A,s'|\hat U_{h_{ij}}|A,s},
\end{align}
which is the origin of the matrix in~\eqref{eq:groupFrenkelAction}. Naively, it would seem as if the site-symmetry matrix can mix any combination of states. However, as $h_{ij}$ is a symmetry of the isolated molecule, its corresponding unitary operator must commute with the monomer Hamiltonian. As a result, the state $\hat U_{h_{ij}}\ket{A,s}$ must have the same excitation energy. For non-degenerate states, assuming real orbitals, this simplifies the result to $\zeta_{A,ij}^{(s,s')} = \zeta_{A,ij}^{(s)} \delta_{ss'}$, with $\zeta_{A,ij}^{(s)} = \pm 1$, whilst for a degenerate state, the matrix is only non-zero for $s'$ within the degenerate manifold containing $s$.

In practice, many $(i,j)$ pairs will map to the same symmetry operation, $h$. Specifically, there will be $n_h = n_\Lambda/n_A$ operations, where $n_\Lambda$ is the order of the space group, and $n_A$ is the number of unique images of $A$. When $n_h = 1$, the site symmetry group only contains the identity element, such that $\zeta^{(s,s')}_{A,h} = \delta_{ss'}$. For non-trivial cases with $n_h \geq 2$, we instead determine the phase matrix using the monomer form factors, but without the need for additional electronic structure calculations. We start with the site-symmetry analogue of~\eqref{eq:densityImage}, and insert a complete set of states to yield
\begin{align}
    \Phi_A^{g \to s}(h^{-1} \vec{r}) &= \braket{A,s|\hat U_{h}^\dagger \hat n(\vec{r})\hat U_h |A,g} \notag \\
    &= \sum_{s'}\zeta^{(s,s')}_{A,h} \Phi_A^{g \to s'}(\vec{r}),
\end{align}
where in the first line we have use the invariance of the ground state under $\hat U_h$, and in the second we have used that $\zeta^{(s,s')}_{A,h}$ must be real for a set of real transition densities. Taking the Fourier transform of both sides, we find
\begin{equation}
    e^{i\vec{q}\cdot \bm\tau_h} f_s(\mathcal{R}^{-1}_h \vec{q}) = \sum_{s'}\zeta^{(s,s')}_{A,h} f_s(\vec{q}).
\end{equation}
To find the site-symmetry matrices, we therefore evaluate the form factor on a handful of points for each transition, on both regular and rotated grids. For degenerate states, we then perform a least-squares fit, whilst for non-degenerate states a simple ratio suffices.
\bibliography{bibliography}
\bibliographystyle{JHEP}

\end{document}